\documentclass[letterpaper,twocolumn,10pt]{article}
\usepackage{usenix2019_v3}
\usepackage{graphicx}
\usepackage{array}
\usepackage{tikz}
\usetikzlibrary{arrows.meta,positioning,shapes.geometric}
\usepackage{xspace}
\usepackage[font=small,labelfont=bf]{caption}
\usepackage{subcaption}
\usepackage{booktabs}
\usepackage{amsmath}
\usepackage{amssymb}
\usepackage[skins,breakable]{tcolorbox}
\usepackage{enumitem}
\setlist[itemize,enumerate]{noitemsep,topsep=1pt,partopsep=0pt,parsep=0pt,leftmargin=1.2em}

\newenvironment{compacttable}[1][t]{%
  \begin{table}[#1]
  \centering
  \footnotesize
  \setlength{\tabcolsep}{2.5pt}%
}{\end{table}}

\definecolor{findingink}{HTML}{385765}
\newcounter{finding}

\newtcolorbox{findingbox}[1]{
  enhanced,
  colback=gray!5,colframe=black!55,boxrule=0.3pt,arc=1pt,
  left=3pt,right=3pt,top=1pt,bottom=1pt,before skip=9pt,after skip=6pt,
  before upper={\widowpenalty=10000\clubpenalty=10000\refstepcounter{finding}\textbf{Takeaway~\thefinding. #1.}\enspace}
}

\newif\ifblind

\newcommand{\sys}{HybridInference\xspace}
\newcommand{\svc}{FreeInference\xspace}
\newcommand{\nimbus}{Nimbus\xspace}
\newcommand{\nimbusnote}{}

\ifblind
  \ifdefined\pdfsuppressptexinfo \pdfsuppressptexinfo=-1 \fi
\fi

\makeatletter
\renewcommand\subsection{\@startsection{subsection}{2}{\z@}{-2.5ex \@plus -1ex \@minus -.2ex}{1.2ex \@plus .2ex}{\normalfont\large\bfseries}}
\renewcommand\subsubsection{\@startsection{subsubsection}{3}{\z@}{-2.2ex \@plus -1ex \@minus -.2ex}{1ex \@plus .2ex}{\normalfont\normalsize\bfseries}}
\makeatother
\begin{document}

\date{}
\title{\Large \bf FreeInference: Serving Agents, with Agents, for Free}
\ifblind
\author{{\rm Anonymous Submission}}
\else
\author{
{\rm Muxin Tian$^{1,*}$}\quad
{\rm William Nixon$^{2,3,*}$}\quad
{\rm Akira van de Groenendaal$^{2,4}$}\quad
{\rm Yiyu Liu$^{2}$}\quad
{\rm Juncheng Yang$^{2}$}\\
{\rm $^1$University of Toronto}\quad
{\rm $^2$Harvard University}\quad
{\rm $^3$University of Chicago}\quad
{\rm $^4$Carnegie Mellon University}
}
\fi
\pagestyle{plain}
\maketitle
\ifblind\else
{\renewcommand\thefootnote{$*$}\footnotetext{Equal contribution.}}
\fi

\begin{abstract}

Broadening access to AI benefits users while generating production workloads valuable for research on efficient large language model (LLM) serving.
Open-weight models alone are insufficient: self-hosting requires computing resources and expertise, while commercial APIs incur recurring costs.

To this end, we operate \svc{}, a free public inference service that, as of December 2026, has served over 19 million requests and about 2 trillion tokens with three part-time maintainers.
To sustain the service with limited resources, we developed \sys{}, an open-source serving gateway that combines local inference engines with elastic external serving capacity.
We complement hybrid inference with simplicity-oriented system design and AI-assisted development and operation, finding maintainer effort increasingly valuable in establishing specifications and maintaining system-wide understanding.
Our production measurements reveal challenges in serving agents: despite substantially longer contexts, coding requests require comparable amounts of uncached input at the median to programmatic API requests, while prefill bursts are often shorter than inference engine initialization times.
We open-source our serving software and will release anonymized production workloads and fine-grained infrastructure telemetry to provide an open observability platform for inference systems research.

\end{abstract}

\section{Introduction}
\label{sec:introduction}

Many professionals now rely on large language models (LLMs) to automate and accelerate their work~\cite{chatgpt_usage,economic_index}.
This widespread use also generates production workloads that, studied alongside the infrastructure serving them, can inform the design and optimization of inference systems~\cite{splitwise,dynamollm}.
However, access to both remains limited~\cite{servegen,burstgpt,mooncake,wang-kvcache,where-time-goes}.

Broadening access to LLMs benefits both users and systems researchers, but open-weight models~\cite{llama3,deepseekv3,qwen3} alone do not make inference widely accessible.
Self-hosting these models requires dedicated compute and operational expertise, and using commercial APIs incurs recurring inference costs~\cite{opentela,frugalgpt,tian2027routewise}.
These costs grow as applications shift from individual interactions to agents that invoke models many times per task~\cite{parrot,react,sweagent,agentix}.
As a result, democratizing access to AI and studying the resulting workloads require both open models and accessible, efficient inference infrastructure.

\begin{figure}[!t]
    \centering
    \includegraphics[width=0.985\columnwidth]{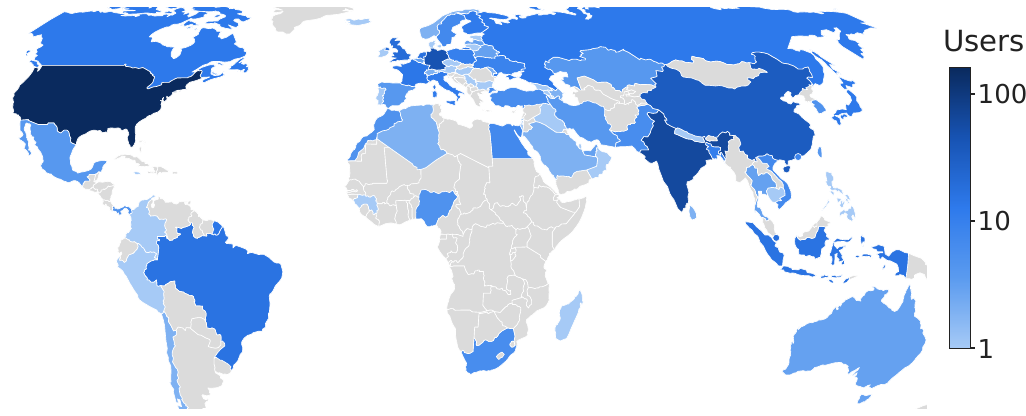}
    \caption{\svc{} serves users worldwide.
        The map shows the distribution of accounts by their
        primary country of use during our trace period
        (\S\ref{sec:trace}).}
    \label{fig:reach}
\end{figure}

We developed \svc{}, a public LLM inference service that provides free access to open-weight models for research, education, and open-source development. 
As of December 2026, our public deployment has served over 19 million requests and about 2 trillion tokens, approved 6,579 user accounts, and received requests from 110 countries and territories (Figure~\ref{fig:reach}).
Unlike commercial inference services, \svc operates with limited computing resources, generates no revenue, and is run by just three part-time maintainers.

To make effective use of our limited computing resources, we build \svc{} on \sys{} (\S\ref{sec:hybrid-design}), an open-source serving gateway that combines local inference engines~\cite{vllm,sglang} and external providers behind a common API.
The central idea is to use local GPUs as primary serving capacity and external providers as elastic capacity, akin to cloud bursting~\cite{seagull}.
\sys{} uses \nimbus{}\nimbusnote{}~\cite{liu2026nimbus} (\S\ref{sec:nimbus}) to decide when and what to offload, and RouteWise~\cite{tian2027routewise} (\S\ref{sec:routewise}) to select an external provider based on serving cost and performance.
This design absorbs transient bursts without provisioning local resources for peak demand. 
For delay-tolerant workloads, currently from our research and teaching distributions, \sys{} provides a batch endpoint that exploits spare local capacity~\cite{conserve}, including idle GPUs harvested from our research testbed and our institution's high-performance computing (HPC) cluster (\S\ref{sec:batch}).
We also prioritize operational simplicity~\cite{lampson_hints}, tolerating bounded imperfections, avoiding unnecessary distributed coordination, and centralizing persistent state to reduce maintenance effort (\S\ref{sec:guidelines}).

We also rely extensively on AI agents to develop and operate
\svc{} (\S\ref{sec:operation}).
In development, 76\% of pull requests (PRs) are recorded as
co-authored by agents, and 88\% as reviewed by AI.
As agents handle much of the implementation, testing, and
review~\cite{sweagent,openhands}, we find maintainer effort
better spent on specifying intended system behavior and
guiding the evolution of the system.
We review changes at three levels: agents review every PR
and audit and refactor the codebase weekly, while maintainers
review merged work weekly and the whole system monthly
(\S\ref{sec:development}).
We invest in reusable development and verification infrastructure,
including production telemetry that allows agents to validate
changes beyond repository tests.
Analyzing our Git history, we find that (1) larger PRs require fixes more often, (2) most agent failures reflect patterns also common among human developers, and (3) agent-led code reviews and audits are valuable, uncovering at least 29\% of identified bugs. 

We also increasingly automate our operations through agents, reducing the urgency for immediate human intervention. For example, analyst agents examine operational data, investigate unexpected system behavior~\cite{cloud_incidents_llm,rcacopilot}, and flag events that warrant maintainer attention, while operator agents handle routine service requests, such as approving registrations and adjusting usage limits, subject to maintainer approval. We find that as agents become increasingly capable, the role of maintainers shifts from execution toward oversight and approval. Nevertheless, understanding system-wide dependencies and verifying the health of individual serving resources remain essential (\S\ref{sec:availability}).

We have observed over 300 distinct agent clients on \svc{}; among labeled workloads, coding alone accounts for 47\% of requests and 77\% of input tokens.
These workloads challenge how serving systems estimate resource demand and provision serving capacity~\cite{agentic_coding_wild,tracelab,cachewise} (\S\ref{sec:llm-workloads}).
Although the median coding request carries approximately 100$\times$ as many input tokens as a programmatic API request, its median uncached input length is comparable due to extensive prefix reuse~\cite{sglang,cachedattention}.
Nevertheless, long contexts impose substantial KV-cache capacity requirements~\cite{mooncake,xie2026strata}, and cache misses can introduce expensive prefills that interfere with ongoing requests~\cite{sarathi,distserve}.
Furthermore, 97\% of large prefill bursts last less than six minutes, often shorter than an inference engine's initialization time~\cite{serverlessllm}.
In a comparison of two consecutive 24-hour periods of production traffic, offloading only 6.1\% of requests to external providers reduced local P99 time per output token from 78 to 26\,ms (\S\ref{sec:performance}).

Our observations suggest that the individual inference request may be an insufficient abstraction for efficiently serving agents.
Agent harnesses execute each task as a sequence of related requests, yet existing inference interfaces reveal little about how these requests relate or which task they serve~\cite{parrot}.
We discuss how agent harnesses and inference systems could coordinate more closely (\S\ref{sec:workload-analysis}), for example through application-provided latency requirements that separate human-interactive requests from delay-tolerant execution, session lifecycle hints that guide KV-cache retention and reclamation~\cite{infercept,continuum,kvflow}, and session-aware request placement~\cite{agentix}.
Conversely, inference systems could provide feedback on expected serving costs and latency to inform how agents manage their contexts.

Together, production workloads and infrastructure telemetry let researchers study both the inference requirements of emerging applications and how these workloads interact with running inference systems.
By sharing our \textit{experiences} and releasing our \textit{software} (\sys{}), anonymized \textit{production workloads} (OpenData), and fine-grained \textit{infrastructure telemetry} (OpenInfra), we seek to establish \svc{} as an open observability platform for inference systems research.
In summary, we make the following contributions:

\begin{itemize}
    \item \textbf{Public inference service.} We present \svc{} and its underlying open-source serving gateway, \sys{}, which combines local and external inference capacity to sustain free inference with limited resources.

    \item \textbf{AI-assisted development and operation.} We share our experiences extensively incorporating AI agents into the development and operation of a production inference service with three part-time maintainers (\S\ref{sec:operation}).
    We distill lessons on the changing role of maintainers, reusable development infrastructure, bugs in AI-assisted changes, reversible changes, production observability, the limitations of automated failure management, and the shift from execution to approval and toward self-evolving agents.

    \item \textbf{Production workloads and infrastructure telemetry.} We characterize nine challenges in serving agents, examining their resource demands, temporal variability, prefix reuse, and interactions with serving infrastructure (\S\ref{sec:workload-analysis}).
    We will release an anonymized production trace of 1.45 trillion tokens (OpenData) and a dataset of 11 million infrastructure measurements and sampled engine request events (OpenInfra), including telemetry sampled every second.
\end{itemize}

\begin{figure*}[t]
    \centering
    \begin{subfigure}[b]{0.1978\textwidth}
        \includegraphics[width=\linewidth]{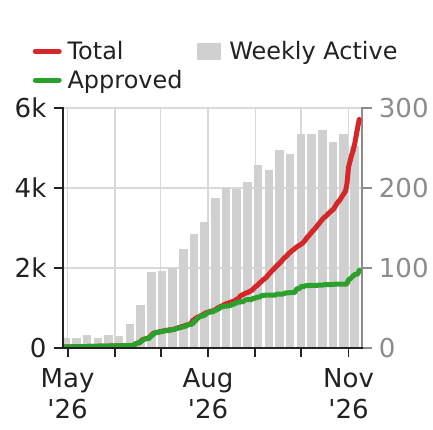}
        \caption{User accounts}
        \label{fig:g1.1:c}
    \end{subfigure}%
    \hfill%
    \begin{subfigure}[b]{0.2143\textwidth}
        \includegraphics[width=\linewidth]{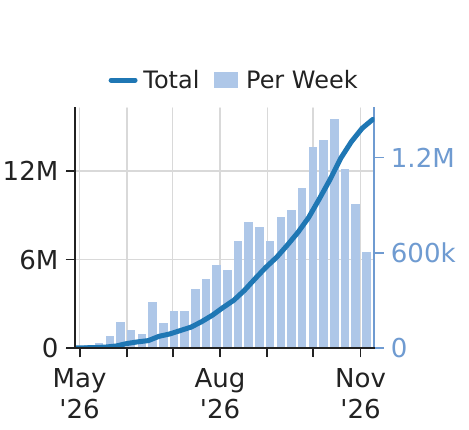}
        \caption{Requests}
        \label{fig:g1.1:a}
    \end{subfigure}%
    \hfill%
    \begin{subfigure}[b]{0.2239\textwidth}
        \includegraphics[width=\linewidth]{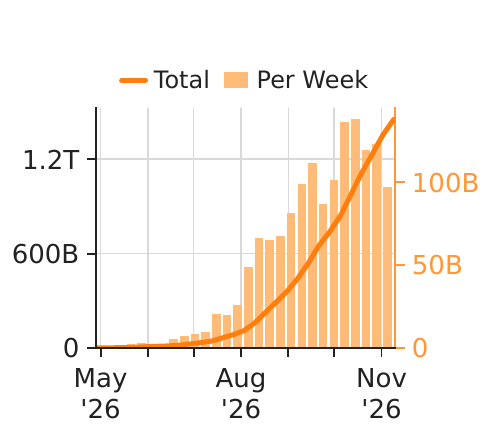}
        \caption{Tokens}
        \label{fig:g1.1:b}
    \end{subfigure}%
    \hfill%
    \begin{subfigure}[b]{0.1876\textwidth}
        \includegraphics[width=\linewidth]{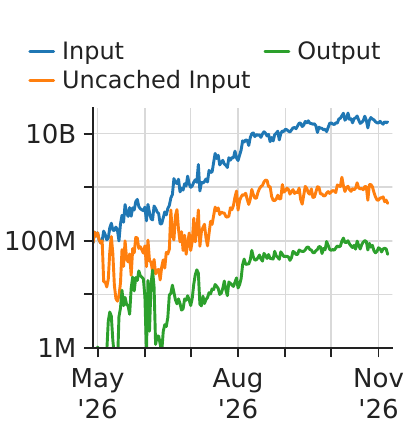}
        \caption{Tokens per day}
        \label{fig:g1.1:d}
    \end{subfigure}%
    \hfill%
    \begin{subfigure}[b]{0.1714\textwidth}
        \includegraphics[width=\linewidth]{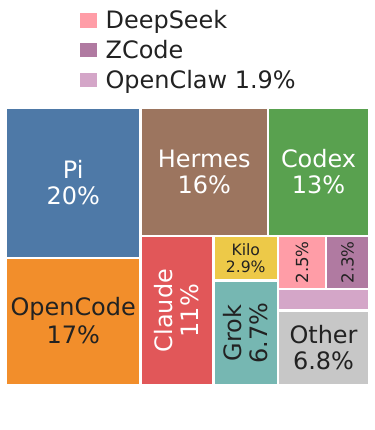}
        \caption{Agent clients}
        \label{fig:g1.1:agents}
    \end{subfigure}%
    \caption{\svc{} has experienced rapid growth in
        inference demand.
        (a--c) Growth in user accounts, requests, and tokens through November 2026.
        (d) Input token usage grows faster than output, with
        most input tokens cached.
        (e) Distribution of identified agent clients.}
    \label{fig:g1.1}
\end{figure*}

\section{\svc{} in a Nutshell}
\label{sec:overview}

We started \svc{} with two complementary goals: to broaden access to AI and to advance research on efficient LLM serving. For the former, we make a broad range of models available to as many users as our resources allow. For the latter, we share the workloads, software, and infrastructure telemetry that operating the service generates. The two goals reinforce each other: more efficient serving lets us support more users, and more usage exposes new challenges for inference systems. \svc{} provides a free, OpenAI- and Anthropic-compatible inference API~\cite{openai_api,anthropic_api} for open-weight language models. 
Users register through a web console, where they can discover models, manage API keys, and inspect their usage. Inference is provided free of charge to approved users on a best-effort basis, subject to account-level usage and concurrency limits. 

\vspace{2pt}\noindent\textbf{Inference resources.}
\svc{} is supported by computing resources from our research group and sponsored serving capacity from industry partners. We host models on dedicated GPU machines and on shared clusters, complementing them with external providers. 
Because these resources differ in cost, availability, and performance, \sys{} places them behind a common interface that lets us adapt the serving infrastructure without changing user applications.

\vspace{2pt}\noindent\textbf{Users.} 
Despite minimal advertising, we had approved 6,579 accounts
by December 2026, with 4,921 more registrations awaiting
review, and had received requests from 110 countries and
territories on six continents.
Users write in at least 28 languages.
Weekly active users have grown steadily,
exceeding 250 in recent weeks (Figure~\ref{fig:g1.1:c}). We hope to continue onboarding new users as our
serving capacity permits.

\vspace{2pt}\noindent\textbf{Traffic and workload.}
\svc{} has served over 19 million requests and 
about 2 trillion tokens to date.
Inference demand has grown by several orders of magnitude
since the launch of the service, with weekly demand now
exceeding 100 billion tokens (Figure~\ref{fig:g1.1:a}--\subref{fig:g1.1:b}).
Input tokens have grown much faster than output tokens,
though most input tokens hit the cache (Figure~\ref{fig:g1.1:d}). We have observed over 300 distinct agent clients, from coding agents such as Codex and Claude Code and personal agents such as OpenClaw and Hermes to specialized agents for automated research and stock trading.
We also serve many programmatic API requests alongside conversational chat.

\section{Design and Implementation}
\label{sec:design}
We design \sys{} to use limited inference resources efficiently, share them
fairly, maintain service availability, and keep operational effort low.

\subsection{Design Requirements}
\label{sec:design-requirements}

Our goal is to maximize access to inference within our
resource and operational constraints. This motivates
four design requirements:

\begin{itemize}
    \item \textbf{Cost-efficient serving.}
    Maximize local GPU usage. Offload only requests that
    cannot meet latency objectives locally
    (\S\ref{sec:nimbus}), selecting providers based on
    cost and latency (\S\ref{sec:routewise}).
    Use spare capacity for delay-tolerant workloads
    (\S\ref{sec:batch}).

    \item \textbf{Availability with limited redundancy.}
    Maintain model availability without replicating every
    component by rerouting requests from failed endpoints
    (\S\ref{sec:implementation}, \S\ref{sec:availability}).

    \item \textbf{Low development and operational overhead.}
    Keep the system simple enough for three part-time
    maintainers to develop and operate with AI assistance
    (\S\ref{sec:guidelines}, \S\ref{sec:operation}).

    \item \textbf{Fair sharing.}
    Prevent individual users from monopolizing free
    inference capacity while supporting diverse workloads
    for research (\S\ref{sec:resource-sharing}).
\end{itemize}
\subsection{\sys{} Design}
\label{sec:hybrid-design}

To keep serving costs sustainable, \sys{} seeks to serve as
much inference demand locally as possible while still meeting
latency objectives.
Doing so is challenging during bursts: local capacity cannot
scale quickly enough to meet demand, and admitting expensive
prefills under load can stall ongoing decoding
(\S\ref{sec:performance}).
External providers offer elastic capacity to absorb these bursts,
but incur monetary costs.
We therefore need to selectively offload requests to balance performance and cost.

\begin{figure}[t]
  \centering
  \resizebox{\columnwidth}{!}{\begingroup
\definecolor{vBlue}{RGB}{52,120,198}%
\definecolor{vBlueBg}{RGB}{234,243,252}%
\definecolor{vGreen}{RGB}{60,150,70}%
\definecolor{vGreenBg}{RGB}{237,247,236}%
\definecolor{vSlate}{RGB}{80,95,115}%
\definecolor{vInk}{RGB}{33,37,41}%
\begin{tikzpicture}[
  x=1cm,y=1cm,
  font=\fontfamily{phv}\selectfont\footnotesize,
  every node/.style={text=vInk,inner sep=0pt,outer sep=0pt,align=center},
  grp/.style={draw=#1,fill=#1Bg,rounded corners=3pt,line width=.7pt,
              dash pattern=on 2pt off 1.5pt},
  comp/.style={draw=#1,line width=.5pt,rounded corners=2pt,fill=white},
  endpoint/.style={draw=vBlue,fill=vBlueBg,line width=.5pt,rounded corners=2pt},
  hdr/.style={font=\fontfamily{phv}\selectfont\footnotesize\bfseries},
  router title/.style={font=\fontfamily{phv}\selectfont\fontsize{9}{10.5}\selectfont\bfseries},
  sub/.style={font=\fontfamily{phv}\selectfont\scriptsize,text=vInk!75},
  criteria/.style={font=\fontfamily{phv}\selectfont\fontsize{5.7}{7.0}\selectfont,text=vInk!80},
  link/.style={draw=vInk!90,line width=.6pt,-{Latex[length=1.55mm,width=1.05mm]}},
]
\draw[grp=vGreen] (1.05,1.09) rectangle (7.12,2.98);
\node[router title] at (4.085,2.70) {%
  \tikz[baseline=-.5ex,x=1cm,y=1cm]{%
    \draw[vGreen!85!black,line width=.85pt,line cap=round] (-.23,0)--(-.10,0);
    \foreach \h in {-.13,0,.13}{%
      \draw[vGreen!85!black,line width=.85pt,line cap=round,-{Latex[length=1.2mm,width=.95mm]}]
        (-.10,0) .. controls (-.015,0) and (-.025,\h) .. (.075,\h) -- (.22,\h);
    }%
  }\hspace{1.5mm}{\color{vGreen!70}\vrule width .55pt height 3.4mm depth .5mm}\hspace{1.5mm}HybridInference Router};
\draw[comp=vGreen] (1.23,1.40) rectangle (4.04,2.32);
\draw[comp=vGreen] (4.40,1.40) rectangle (6.94,2.32);
\node[hdr] at (2.635,2.07) {\nimbus{}};
\node[criteria] at (2.635,1.65) {KV Cache\,\textperiodcentered\,Load\,\textperiodcentered\,TTFT/TPOT};
\node[hdr] at (5.67,2.07) {RouteWise};
\node[criteria] at (5.67,1.65) {Latency\,\textperiodcentered\,Cost\,\textperiodcentered\,Capacity};
\begin{scope}[shift={(.40,1.86)}]
  \fill[vInk] (0,.17) circle (.105);
  \fill[vInk] (-.19,-.055) .. controls (-.19,.14) and (.19,.14) .. (.19,-.055)
    --cycle;
  \node[hdr] at (0,-.235) {Client};
\end{scope}
\draw[endpoint] (1.15,.06) rectangle (4.43,.79);
\node[hdr,text=vBlue!80!black,anchor=west,font=\fontfamily{phv}\selectfont\bfseries\fontsize{7}{8.5}\selectfont] at (1.31,.54) {Local Engine};
\node[sub,anchor=west] at (1.31,.28) {Our GPUs};
\foreach \gx in {3.35,4.00}{
  \begin{scope}[shift={(\gx,.425)}]
    \foreach \p in {-.10,0,.10}{
      \draw[draw=vInk!85,line width=.65pt,line cap=round]
         (\p,-.195)--(\p,-.265) (\p,.195)--(\p,.265)
         (-.195,\p)--(-.265,\p) (.195,\p)--(.265,\p);
    }
    \draw[draw=vInk!85,fill=white,line width=.65pt,rounded corners=1.1pt]
        (-.195,-.195) rectangle (.195,.195);
    \node[font=\fontfamily{phv}\selectfont\bfseries\fontsize{4.5}{5.5}\selectfont] at (0,0) {GPU};
  \end{scope}
}
\foreach \py/\name in {2.80/Provider A,1.86/Provider B,.92/Provider C}{
  \draw[endpoint] (7.68,\py-.27) rectangle (9.48,\py+.27);
  \begin{scope}[shift={(7.92,\py-.035)},scale=.44]
    \path[fill=vSlate] (-.25,-.13)
      .. controls (-.41,-.13) and (-.43,.10) .. (-.26,.14)
      .. controls (-.23,.30) and (-.02,.32) .. (.07,.19)
      .. controls (.20,.25) and (.34,.15) .. (.33,.04)
      .. controls (.46,-.02) and (.39,-.13) .. (.25,-.13) -- cycle;
  \end{scope}
  \draw[vSlate!65,line width=.45pt] (8.13,\py-.15)--(8.13,\py+.15);
  \node[hdr,anchor=west,font=\fontfamily{phv}\selectfont\bfseries\fontsize{6.3}{7.5}\selectfont] at (8.23,\py) {\name};
}
\draw[link] (.70,1.86)--(1.23,1.86);
\draw[link] (4.04,1.86)--(4.40,1.86);
\draw[link] (2.635,1.40)--(2.635,.79);
\draw[link] (6.94,2.10)--(7.68,2.80);
\draw[link] (6.94,1.86)--(7.68,1.86);
\draw[link] (6.94,1.62)--(7.68,.92);
\end{tikzpicture}%
\endgroup%
}
  \caption{\sys{} combines local and external
      serving capacity. \nimbus{} determines when and what
      to offload, while RouteWise selects an external
      provider.}
  \label{fig:lifecycle}
\end{figure}
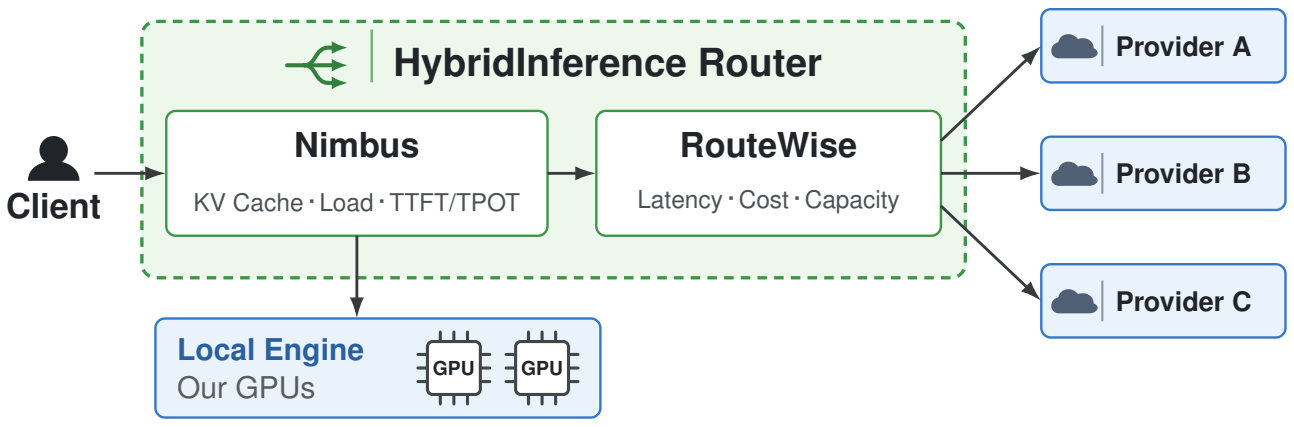

To realize this design, \sys{} maintains a pool of local engines
and external providers for each model (Figure~\ref{fig:lifecycle}).
For interactive requests, \nimbus{} decides when and what
to offload (\S\ref{sec:nimbus}), while RouteWise selects
an external provider for each offloaded request
(\S\ref{sec:routewise}). 
We formulate the problems they solve and summarize their
approaches below.
For batch workloads, \sys{} instead exploits spare
capacity through a batch endpoint that runs requests at low
priority on local engines and harvested GPUs
(\S\ref{sec:batch}).

\subsubsection{Request Offloading via \nimbus{}}

\label{sec:nimbus}
\label{sec:request-orchestration}

Agent requests arrive in bursts, motivating the use of external
providers to supplement local serving capacity. On a shared
inference engine, expensive prefills can cause head-of-line
blocking for queued requests and stall ongoing decoding,
increasing latency even for short requests
(\S\ref{sec:performance}). To make effective use of external capacity, we need to
(1) determine which requests to offload, as even requests
with long inputs may be inexpensive to serve locally if
much of their input is cached, and (2) decide when to
offload, as offloading too early leaves local capacity
underutilized, while waiting too long risks violating
latency objectives. \sys{} uses the uncached input length
and current engine load to predict local serving latency
and guide offloading decisions.

\vspace{2pt}\noindent\textbf{Problem formulation.}
Let $R$ be the set of requests, $\mathcal{O}$ the offloaded requests,
and $c_r$ the cost of offloading request $r$. The objective minimizes
offloading cost under bounds $T_r$ on time to first token (TTFT) and
$\tau$ on time per output token (TPOT).
\begin{equation}
\min_{\mathcal{O} \subseteq R} \; \sum_{r \in \mathcal{O}} c_r
\quad \text{s.t.} \quad
\mathrm{TTFT}_r \leq T_r,\;
\mathrm{TPOT}_r \leq \tau.
\label{eq:offloading}
\end{equation}
The TTFT bound applies to all requests, and the TPOT bound applies
only to locally served requests.

\vspace{2pt}\noindent\textbf{Approach.}
\sys{} incorporates \nimbus{}~\cite{liu2026nimbus} to make these decisions online.
\nimbus{} uses the execution and cache state of local engines to 
predict whether admitting a request would satisfy its TTFT 
objective without violating the TPOT objective of ongoing 
requests.
To maximize opportunities for local execution, \nimbus{} defers 
offloading until the latest time that allows external execution 
to meet the TTFT objective.
For a request arriving at time $a_r$, this cutoff is
$o_r = a_r + T_r - \hat{T}^{\mathrm{ext}}_r$, where 
$\hat{T}^{\mathrm{ext}}_r$ is its predicted external TTFT.
Consequently, \nimbus{} tends to retain requests with cached 
prefixes locally while offloading computationally expensive 
prefills during bursts (\S\ref{sec:performance}).

\subsubsection{Provider Selection via RouteWise}
\label{sec:routewise}

Once a request is offloaded, \sys{} must decide which external
provider to use.
The availability of the same model across multiple providers
creates an opportunity to optimize serving cost and performance.
However, providers differ in pricing, serving performance,
and available capacity.
While metered APIs charge per token, our sponsored APIs
provide inference capacity free of charge subject to usage
and concurrency limits.
Furthermore, provider performance varies over time, and prefix
caching affects the cost and latency of serving a request.
Thus, the best provider depends on both the request characteristics and the current environment.

\vspace{2pt}\noindent\textbf{Problem formulation.}
Our objective is to minimize inference latency within a given
spending budget.
Let $\pi$ denote a feasible routing policy that respects provider
usage and concurrency limits, and let $T_r(\pi)$ and $C_r(\pi)$
denote the TTFT and monetary cost of serving request $r$ under
$\pi$, respectively.
Given a set of requests $R$ and a budget $B$, we aim to
\begin{equation}
\min_{\pi} \quad \sum_{r \in R} \mathbb{E}[T_r(\pi)]
\qquad
\text{s.t.} \quad \sum_{r \in R} \mathbb{E}[C_r(\pi)] \leq B
\label{eq:provider-routing}
\end{equation}

\vspace{2pt}\noindent\textbf{Approach.}
RouteWise~\cite{tian2027routewise} solves this online routing problem.
The key insight is that sponsored capacity, despite incurring
no monetary cost, carries an opportunity cost: consuming
limited capacity for one request may force subsequent requests
onto metered APIs.
RouteWise accounts for the scarcity of sponsored capacity
through an effective cost and maintains online estimates of
provider latency and per-request serving cost.
It uses these estimates to select providers while respecting
their capacity constraints.
To mitigate tail latency, RouteWise selectively hedges requests
across providers at the expense of additional resource consumption.

\subsubsection{Batch Endpoint on Harvested Resources}
\label{sec:batch}
Besides the public service, we run distributions of \sys{} for research and teaching (\S\ref{sec:distributions}), where some projects run benchmarks at scale.
Unlike agent workloads, these jobs are not latency-sensitive, but they issue many requests.
Serving them on the interactive path would take capacity from interactive users or, once offloaded, spend our external budget on requests that do not need fast responses.

\sys{} therefore provides a batch endpoint, modeled on OpenAI's Batch API, that serves these jobs at low priority.
Students and researchers submit batches of requests to the endpoint and poll it until a batch completes, while the gateway keeps their requests in persistent queues.
Batch requests run only on engines we host, never on external providers.
They also yield to interactive traffic: a model's cap on concurrent batch requests shrinks by the number of interactive requests in flight on that model.

Because batch requests can wait, they can also use GPUs that interactive serving cannot rely on.
On our research testbed, a proxy starts a batch engine on a GPU only after lab members have left it idle for ten minutes.
It stops the engine within about ten seconds when a lab member starts a process or places a hold on the GPU.
Routes to these engines never serve interactive requests.
On our institution's HPC cluster, a scheduler submits an hour-long Slurm job for a model when requests for it arrive.
Such short jobs fill idle gaps in the cluster's schedule, may run on preemptible partitions, and stop after five minutes without requests.
While a model waits for a GPU or its engine is preempted, the gateway returns its batch requests to the queue without counting a failed attempt.
Batch jobs thus advance on capacity that interactive serving leaves unused, without spending our external budget.

\subsection{Simplicity over Best Practices}
\label{sec:guidelines}
With three part-time maintainers, we favor simple designs over many practices of large-scale serving systems whenever their costs are bounded and acceptable for a free, best-effort service.
We follow four guidelines in making trade-offs.
As coding agents let more small teams build systems for small communities, we believe these guidelines can help others.

\begin{figure}[!t]
    \centering
    \begin{subfigure}[b]{0.4925\columnwidth}
        \includegraphics[width=\linewidth]{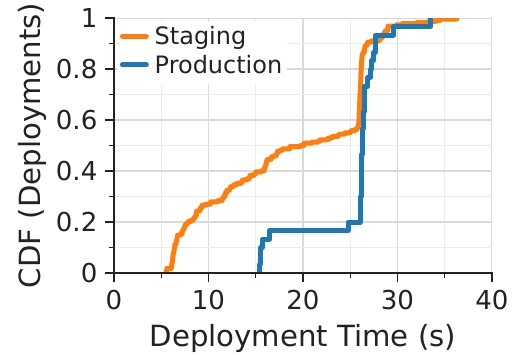}
        \caption{Deployment duration}
        \label{fig:g5.3:replacement}
    \end{subfigure}%
    \hfill%
    \begin{subfigure}[b]{0.4925\columnwidth}
        \includegraphics[width=\linewidth]{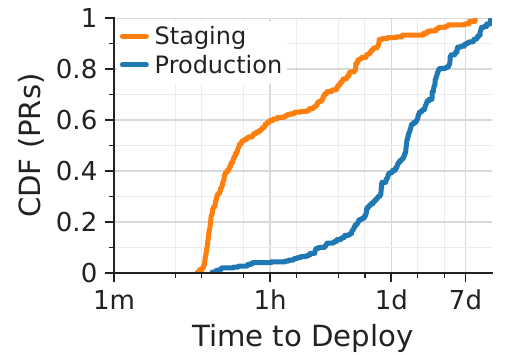}
        \caption{Release latency}
        \label{fig:g5.3:since_merge}
    \end{subfigure}%
    \caption{Changes reach production regularly with short
        deployment interruptions in early releases.
        (a) Deployment duration.
        (b) Time from PR merge to deployment.}
    \label{fig:g5.3}
\end{figure}

\vspace{2pt}\noindent\textbf{Tolerate bounded imperfection.}
We accept small, bounded errors when removing them would add much complexity or overhead.
For example, because output length is unknown until a request completes, the gateway admits a request when its estimated cost fits the user's remaining usage limit and deducts the actual cost afterward (\S\ref{sec:resource-sharing}).
Users can therefore slightly exceed their usage limits, but we avoid reserving the worst-case cost of every request.
Similarly, the gateway polls the database for configuration every few seconds instead of being notified of changes, so a change takes up to ten seconds to apply.
We also target 99\% uptime rather than higher availability, as discussed next.

\vspace{2pt}\noindent\textbf{Prefer a single node over a distributed system.}
Each deployment runs one gateway process, which keeps coordination state in memory, and one PostgreSQL database on the same host.
Our 99\% uptime target tolerates about seven hours of downtime per month.
Early releases interrupted service for about 25 seconds each (Figure~\ref{fig:g5.3:replacement}), using only minutes of this budget, and releases now hand over to a new gateway process on the same node without downtime (\S\ref{sec:implementation}).
Moreover, the bottleneck of LLM serving is the inference engines, not the gateway.
An engine serves at most tens of thousands of tokens, or about ten requests, per second, whereas one gateway process can relay thousands of requests per second.
\svc{} averages about one request per second, so distributing the gateway would add complexity without adding useful capacity.
The cost is that a failure of the node or its dependencies interrupts the whole service, as in our two longest outages (\S\ref{sec:availability}).

\vspace{2pt}\noindent\textbf{Keep state in one place.}
Our configuration was initially scattered across environment files, the database, and settings hard-coded on the deployment server.
We have since moved all operational configuration into the database, where maintainers change models, routing policies, and user access at runtime through an administrative console (\S\ref{sec:release}).
Only the database connection and host networking remain in environment files, and host-specific settings, such as the GPUs an engine uses, are detected automatically.
Recovering from a failure thus requires only redeploying the service, which takes seconds, and restoring the database from its daily backup.

\vspace{2pt}\noindent\textbf{Favor speed of change.}
Agents write and review most changes and help diagnose production failures, while maintainers write specifications and periodically review the whole system rather than each change (\S\ref{sec:development}, \S\ref{sec:maintenance}).
Merged changes reach staging automatically and are validated on a small share of production traffic (\S\ref{sec:implementation}) rather than in an isolated test environment.
Requests that staging answers are logged in its own database rather than in production's, a gap we accept to keep the two deployments independent.
Fast changes are affordable because we keep most of them reversible (\S\ref{sec:release}).

\begin{figure}[t]
    \centering
    \begin{subfigure}[b]{0.3015\columnwidth}
        \includegraphics[width=\linewidth]{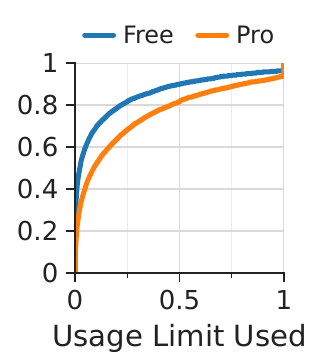}
        \caption{CDF of days}
        \label{fig:g3.1:c}
    \end{subfigure}%
    \hfill%
    \begin{subfigure}[b]{0.3331\columnwidth}
        \includegraphics[width=\linewidth]{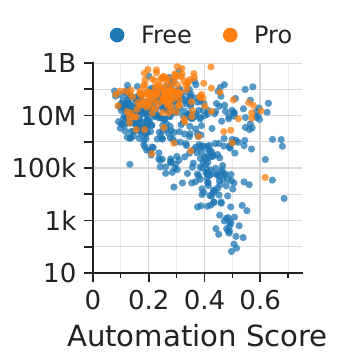}
        \caption{Daily tokens}
        \label{fig:g3.1:d}
    \end{subfigure}%
    \hfill%
    \begin{subfigure}[b]{0.3504\columnwidth}
        \includegraphics[width=\linewidth]{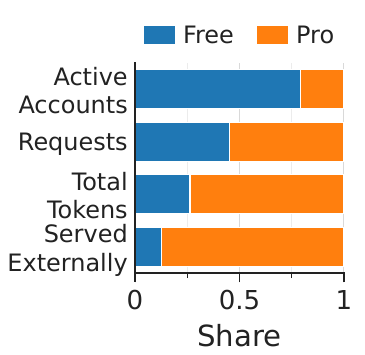}
        \caption{Usage by tier}
        \label{fig:g3.1:b}
    \end{subfigure}%
    \caption{Users differ substantially in their resource
        requirements but rarely exhaust their daily usage limits.
        (a) Fraction of daily usage limits consumed.
        (b) Relationship between automation and token usage.
        (c) Resource usage across access tiers.}
    \label{fig:g3.1}
\end{figure}

\subsection{Resource Sharing Policies}
\label{sec:resource-sharing}

We offer two tiers of access, Free and Pro, both free
of charge, to accommodate users with different resource
requirements. Users initially join the Free tier and
may request Pro access, which provides higher daily
usage and concurrency limits and access to more models.

\vspace{2pt}\noindent\textbf{Resource accounting.}
We express resource usage in monetary terms to provide
a common unit of accounting across models and providers.
We price input, cached input, and output tokens using
provider API prices. Each account is assigned a daily
usage limit, but users are not charged for inference.
Before admitting a request, the gateway reserves its
estimated cost from the remaining usage limit. Upon completion
or cancellation, the gateway releases the reservation
and deducts the actual cost from the usage limit.

\vspace{2pt}\noindent\textbf{Resource limits.}
We favor generous daily usage limits but stricter
account-level concurrency limits. Generous daily usage limits
accommodate fluctuations in user demand, with users in
both tiers consuming less than half of their usage limits
on most active days (Figure~\ref{fig:g3.1:c}).
However, we found that a small number of users issuing
many concurrent requests could quickly overload our
serving infrastructure and degrade performance for others.
We therefore lowered the default concurrency limit. Surprisingly, average daily token usage barely changed, suggesting that many users can adapt to lower concurrency.
We grant higher concurrency case by case.

\vspace{2pt}\noindent\textbf{Traffic shaping.}
We grant Pro access based on observed user behavior,
prioritizing human-driven workloads over fully automated
ones. To tell them apart, we compute an account-level automation score from signals of human involvement: diurnal activity, gaps between requests, variation in prompt lengths, and the use of agent tools that ask for user input. We favor users with lower automation
scores (Figure~\ref{fig:g3.1:d}), while also considering
their stated use cases and observed usage patterns in the
Free tier. Pro accounts make up about one fifth of active accounts but nearly three quarters of token usage, and an even larger share of externally served inference (Figure~\ref{fig:g3.1:b}).
By granting additional resources to vetted users, we seek
to ensure that our production workloads largely reflect
how humans use LLMs rather than automations.

\subsection{Implementation and Deployment}
\label{sec:implementation}

\svc{} is our public deployment of \sys{}.
Operating it as a free service and a research platform
determines how we provision resources and run
the deployment.

\vspace{2pt}\noindent\textbf{Serving resources.}
We serve models with SGLang and vLLM on NVIDIA H200 GPUs, RTX PRO 6000 Blackwell GPUs, and DGX Spark systems. 
Our research and teaching distributions also run batch work on harvested GPUs (\S\ref{sec:batch}).
External capacity combines metered APIs and capacity sponsored by industry partners, accessed directly or through aggregators such as OpenRouter~\cite{openrouter}. We often introduce a new model through external providers and self-host it once it shows sustained demand, as we did for models from the DeepSeek, Qwen, and GLM families. By the final week of our trace period (\S\ref{sec:trace}), local engines served nearly 90\% of token usage.

\vspace{2pt}\noindent\textbf{Deployment.}
\svc{} consists of a FastAPI gateway, a Next.js
frontend, and a PostgreSQL database.
We run a production instance and a staging instance in
separate regions, each on a single node
(\S\ref{sec:guidelines}).
Releases replace the gateway without downtime: a new
gateway process starts alongside the old one and takes
over new traffic, while the old process drains without
cutting active streams.
The old process stops only after an atomic seal confirms that all in-flight requests have finished and their logs and spending are in the database.
Staging automatically receives merged changes and, as a
low-weight endpoint in the production serving pool, 
is assigned 1\% of the routing weight for most models before
the changes are promoted.
It also serves as a fallback for models unavailable in
production, with access to higher-cost external providers
reserved for outages. 
A status monitor sends one-token probes to every model every 20 minutes and alerts only when a model fails four consecutive probes or recovers. 
These alerts reach Slack alongside those of our other monitoring (\S\ref{sec:maintenance}), and agents group related alerts into events (\S\ref{sec:availability}).

\section{AI-Assisted Development and Operation}
\label{sec:operation}

We develop and operate \svc{} with a small team of
three part-time maintainers, relying extensively on AI agents
for software development, deployment, monitoring, and maintenance.

\subsection{Developing with Agents}
\label{sec:development}

\begin{figure}[!t]
    \centering
    \begin{subfigure}[t]{0.3346\columnwidth}
        \includegraphics[width=\linewidth]{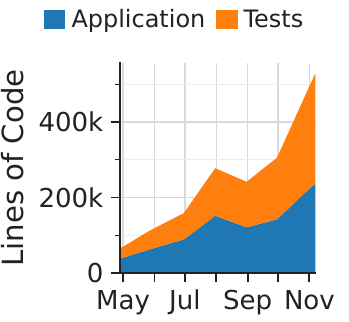}
        \caption{Codebase size}
        \label{fig:g5.1:a}
    \end{subfigure}%
    \hfill%
    \begin{subfigure}[t]{0.3238\columnwidth}
        \includegraphics[width=\linewidth]{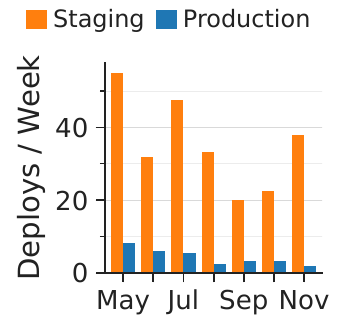}
        \caption{Deployment rate}
        \label{fig:g5.1:b}
    \end{subfigure}%
    \hfill%
    \begin{subfigure}[t]{0.3266\columnwidth}
        \includegraphics[width=\linewidth]{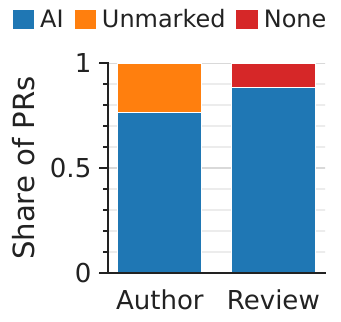}
        \caption{PR authorship}
        \label{fig:g5.1:c}
    \end{subfigure}%
    \caption{AI agents participate extensively in continuous
        development.
        (a) Growth of application and test code.
        (b) Deployment frequency in staging and production.
        (c) AI participation in PR authorship and review.}
    \label{fig:g5.1}
\end{figure}

\begin{figure}[!t]
    \centering
    \resizebox{\columnwidth}{!}{\begingroup
\definecolor{vBlue}{RGB}{52,120,198}%
\definecolor{vBlueBg}{RGB}{234,243,252}%
\definecolor{vGreen}{RGB}{60,150,70}%
\definecolor{vSlate}{RGB}{80,95,115}%
\definecolor{vSlateBg}{RGB}{242,244,247}%
\definecolor{vInk}{RGB}{33,37,41}%
\begin{tikzpicture}[
 x=1cm,y=1cm,
 font=\fontfamily{phv}\selectfont\fontsize{7}{8.2}\selectfont,
 every node/.style={text=vInk,inner sep=0pt,outer sep=0pt,align=center,
             execute at begin node=\strut,execute at end node=\strut},
 grp/.style={draw=#1,fill=#1Bg,rounded corners=3pt,line width=.7pt,
             dash pattern=on 2pt off 1.5pt},
 comp/.style={draw=#1,line width=.5pt,rounded corners=2pt,fill=white},
 group title/.style={font=\fontfamily{phv}\selectfont\bfseries\fontsize{8}{9.4}\selectfont},
 hdr/.style={font=\fontfamily{phv}\selectfont\bfseries\fontsize{7.5}{8.8}\selectfont},
 sub/.style={text=vInk!80},
 edge label/.style={text=vInk!85},
 wire/.style={draw=vInk!90,line width=.6pt},
 link/.style={wire,-{Latex[length=1.55mm,width=1.05mm]}},
]
\draw[grp=vSlate] (.01,3.54) rectangle (8.46,4.67);
\node[group title,text=vSlate!90!black] at (4.235,4.49) {Periodic Maintainers};
\draw[grp=vBlue] (.01,.01) rectangle (8.46,1.61);
\node[group title,text=vBlue!80!black] at (4.235,1.42) {Weekly Agents};
\foreach \xa/\xb/\name/\desc in {.01/1.55/Issue/{Bug\,\textperiodcentered\,Feature\,\textperiodcentered\\Proposal},1.875/3.775/Implement/{Maintainer\,\textperiodcentered\,Agent},4.10/7.04/PR Review/{Agents\,\textperiodcentered\,CI\\Architectural Human Review},7.37/8.46/Merge/{Squash\\to Dev}}{
 \draw[comp=vGreen] (\xa,2.01) rectangle (\xb,3.00);
 \node[hdr] at ({(\xa+\xb)/2},2.81) {\name};
 \node[sub] at ({(\xa+\xb)/2},2.36) {\desc};
}
\draw[link] (1.55,2.505)--(1.875,2.505);
\draw[link] (3.775,2.505)--(4.10,2.505);
\draw[link] (7.04,2.505)--(7.37,2.505);
\draw[link] (5.57,3.00)--(5.57,3.18)--(2.825,3.18)--(2.825,3.00);
\node[edge label] at (4.1975,3.345) {Fix Findings};
\foreach \xa/\xb/\name/\desc in {.10/2.10/Auditors/{Perf.\,\textperiodcentered\,Security\,\textperiodcentered\\Efficiency},2.19/4.19/Browser Agents/{User\,\textperiodcentered\,Admin},4.28/6.28/SRE Agent/{Read-Only\\DB\,\textperiodcentered\,Hosts\,\textperiodcentered\,Logs},6.37/8.37/Refactor Agent/{Code Cleanup\\Doc Updates}}{
 \draw[comp=vBlue] (\xa,.10) rectangle (\xb,1.08);
 \node[hdr] at ({(\xa+\xb)/2},.89) {\name};
 \node[sub] at ({(\xa+\xb)/2},.445) {\desc};
}
\draw[wire] (1.10,1.08)--(1.10,1.20) (3.19,1.08)--(3.19,1.20);
\draw[link] (5.28,1.08)--(5.28,1.20)--(.45,1.20)--(.45,2.01);
\draw[link] (6.70,1.08)--(6.70,2.01);
\node[edge label,anchor=west] at (.55,1.80) {Issues};
\node[edge label,anchor=east] at (6.60,1.80) {PRs};
\draw[comp=vSlate] (.10,3.63) rectangle (4.19,4.30);
\node[hdr] at (2.145,4.12) {Monthly System Review};
\node[sub] at (2.145,3.81) {Design\,\textperiodcentered\,Direction};
\draw[comp=vSlate] (4.28,3.63) rectangle (8.37,4.30);
\node[hdr] at (6.325,4.12) {Weekly Code Review};
\node[sub] at (6.325,3.81) {Merged Work};
\draw[link] (7.915,3.00)--(7.915,3.54);
\node[edge label,anchor=east] at (7.815,3.265) {Changes};
\draw[link] (.78,3.54)--(.78,3.00);
\node[edge label,anchor=west] at (.88,3.265) {Specs};
\end{tikzpicture}%
\endgroup%
}
    \caption{Development and verification at three levels.
(1) Agents review every PR, with maintainer review required
for architectural changes.
(2) Scheduled agents audit and refactor the codebase,
exercise the staging deployment, and inspect production
systems weekly, contributing through issues and PRs.
(3) Maintainers review merged work weekly and the overall
system design and direction monthly.}
    \label{fig:dev-workflow}
\end{figure}
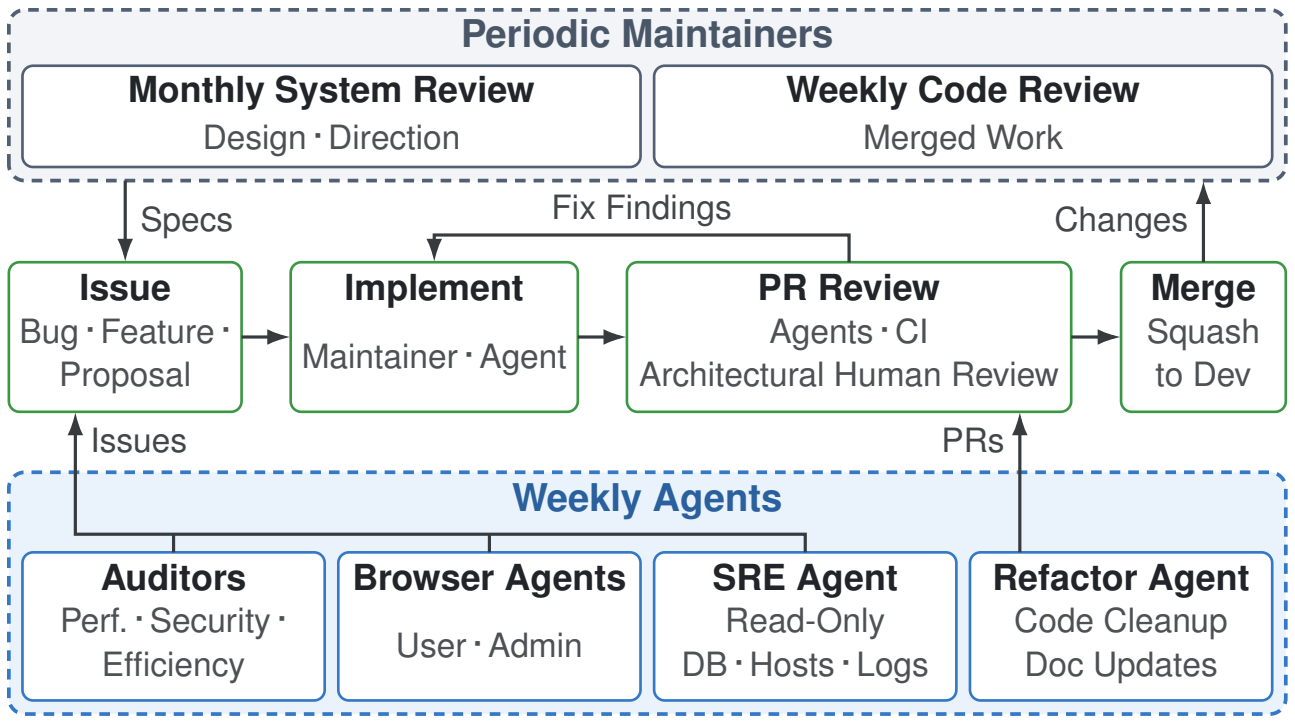

\vspace{2pt}\noindent\textbf{Agents in the development loop.}
Our development workflow increasingly revolves around
specifications: maintainers establish intended behavior,
while agents implement changes, write tests, and address
review feedback.
Our application and test codebases have grown to over
half a million lines of code, with dozens of deployments
each week (Figure~\ref{fig:g5.1:a}--\subref{fig:g5.1:b}). Based on recorded GitHub
metadata, 76\% of PRs are co-authored by agents
and 88\% are reviewed by AI (Figure~\ref{fig:g5.1:c}). Without AI assistance, we would not have envisioned
undertaking a project of this scale. We review changes at three levels
(Figure~\ref{fig:dev-workflow}): agents now review every PR,
scheduled agents audit and refactor the codebase every
week, and maintainers review merged work weekly and the
whole system monthly.

\vspace{2pt}\noindent\textbf{PR review.}
Each change starts with an issue describing a bug,
a feature, or a design proposal.
A maintainer or an agent implements the change on a branch,
and typically two to three agents review the resulting PR.
The author addresses their findings, and once continuous
integration (CI) passes, the PR is squashed and merged
into the development branch.
We require additional maintainer review only for architectural changes.
We ask agents to keep PRs small, as larger PRs require
fixes far more often (\S\ref{sec:fixes}).
Although agents handle most implementation and review,
maintainers remain responsible for deciding what should
be implemented.
Community members contribute through issues, and we accept
code from new contributors only if they have prior
open-source work.
Maintainers review community-submitted issues before agents
act on them: an agent once implemented a requested feature
that could have introduced a security issue.
Agents catch implementation defects well, but iterative
review cannot resolve ambiguous specifications.
In one instance, a change underwent approximately
25 rounds of review, exhausting our usage limits, 
before a maintainer resolved a question
about its intended behavior.
We now cap review rounds and find maintainer effort
more valuable in establishing specifications than
overseeing individual changes.

\vspace{2pt}\noindent\textbf{Weekly scheduled agents.}
Scheduled agents look for problems that may not be
apparent in a single PR.
Every week, we run three types of agents:
(1) auditors that review the codebase for performance,
efficiency, and security improvements;
(2) browser agents that interact with the staging
deployment as users and administrators; and
(3) a site reliability engineering (SRE) agent with
read-only access to the production database, systems,
and logs.
These agents raise issues that enter the per-PR workflow.
Such reviews have been effective, identifying
16\% of the bugs we later fixed (\S\ref{sec:fixes}).
In addition, a refactoring agent opens PRs to simplify
the code, remove unnecessary tests, and keep documentation
up to date.
To contain cost, each agent performs one in-depth
run per week.

\vspace{2pt}\noindent\textbf{Periodic maintainer review.}
As agents become more capable of reviewing individual
changes, we devote more attention to how the overall
system evolves.
Every week, maintainers meet to sync on
recent changes, and every month they review the design
and direction of the system as a whole.
These reviews let us step back from feature development
to understand the system we have built, revisit earlier
design trade-offs, and check that components fulfill
their responsibilities and together meet system-wide
requirements.
We incorporate these lessons into specifications,
reusable instructions, and regression tests.

\vspace{2pt}\noindent\textbf{Context as infrastructure.}
We invest in reusable development infrastructure to
reduce the effort and cost of recurring engineering tasks.
We document system components and their requirements,
maintain reusable instructions (e.g., agent skills),
and translate requirements into tests where possible.
These investments pay off because agents start every task with limited context about the system.
We discourage scattered development notes and unnecessary
comments, which can become stale, consume context, and
mislead subsequent agents. Instead, we favor concise,
topic-specific documentation in designated locations
that maintainers can keep up to date.
Parallel development with agents also motivates us to
isolate development environments and optimize recurring
procedures. For example, agents in separate worktrees
could still interfere through shared databases and
subprocess environments, which we now isolate at the
working-copy level. Sharing a database container across
independent test databases reduced test execution time
from 78 to approximately 15 seconds.

\vspace{2pt}\noindent\textbf{PRs as project memory.}
Another valuable source of context is our Git history,
which records how the system has evolved.
Rather than accumulating development notes in the
repository, we invest in documenting the rationale
behind changes in PRs.
With this practice, the median PR description in \sys{} grew from about 110 words in May 2026 to over 550 words in November, and the share with a dedicated motivation section rose from 6\% to 71\%.
This history serves as an archive of design decisions
that agents can consult as needed without consuming
context during unrelated tasks.
We also find it valuable for onboarding new maintainers
and revisiting earlier design trade-offs.\footnote{It also
came in handy when writing this paper.}

\begin{findingbox}{Maintainers as orchestrators}
Agents shift maintainer effort from implementation to specifying behavior, reviewing designs, and guiding the system's evolution. Good engineering practices matter even more.
\end{findingbox}

\begin{figure}[!t]
    \centering
    \begin{subfigure}[b]{0.49\columnwidth}
        \includegraphics[width=\linewidth]{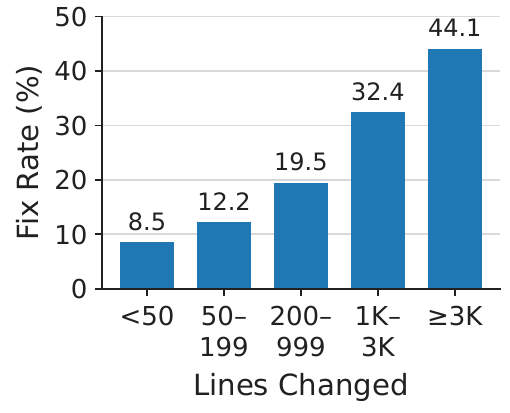}
        \phantomsubcaption%
        \label{fig:fixes:size}
    \end{subfigure}%
    \hfill%
    \begin{subfigure}[b]{0.49\columnwidth}
        \includegraphics[width=\linewidth]{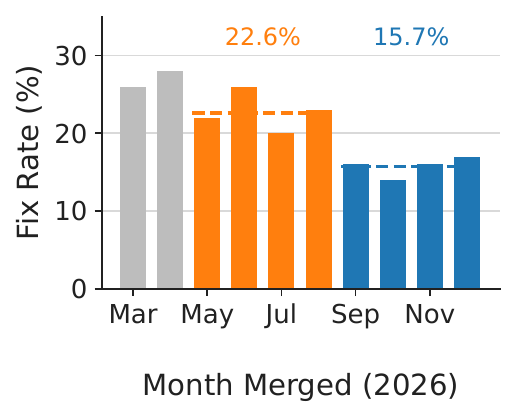}
        \phantomsubcaption
        \label{fig:fixes:month}
    \end{subfigure}%
    \vspace{-1em}
    \caption{Fraction of merged PRs that require subsequent
    fixes, reverts, or removal.
    (a) By PR size, measured in lines added and deleted.
    (b) By merge month, with dashed lines indicating the
    aggregate fix rates for May--August and September--December.}
\end{figure}

\begin{compacttable}
    \caption{Classification of bugs fixed by subsequent
        PRs. Median days measures the time from the merge of
        the original PR to the merge of its fix.}
    \label{tab:fixes}
    \begin{tabular}{@{}lrr@{}}
        \toprule
        \textbf{Root cause} & \textbf{Share} & \textbf{Days} \\
        \midrule
        Incorrect external assumptions     & 16\% & 1.4 \\
        Incomplete changes                 & 15\% & 3.4 \\
        Unhandled edge cases               & 12\% & 21.6 \\
        Incorrect internal assumptions     & 11\% & 3.8 \\
        Specification mismatch             &  8\% & 6.7 \\
        Security vulnerabilities           &  7\% & 20.2 \\
        Configuration/environment mismatch  &  7\% & 1.6 \\
        Faulty error handling              &  5\% & 22.9 \\
        Faulty tests                       &  5\% & 15.3 \\
        \midrule
        \textbf{Detection method} & & \\
        \midrule
        Code audit                              & 16\% & 5.0 \\
        Code review                             & 13\% & 0.5 \\
        CI or test failure                      &  8\% & 2.3 \\
        User report                             &  8\% & 6.7 \\
        Unrelated development work              &  8\% & 56.2 \\
        Production or staging incident          &  8\% & 27.2 \\
        Monitoring or alert                     &  7\% & 10.8 \\
        Unknown                                 & 28\% & 7.9 \\
        \bottomrule
    \end{tabular}
\end{compacttable}

\subsection{Pitfalls of Developing with Agents}
\label{sec:fixes}

We analyze the PR history of \sys{} to understand
the pitfalls of developing with agents.
Of the 1,633 PRs merged between March and December
2026, most co-authored by agents, 19.5\% introduced
changes that were later fixed, reverted, or removed.

\vspace{2pt}\noindent\textbf{PR size and type.}
As expected, larger PRs are more likely to require
fixes: the fix rate increases from 8.5\% for PRs
under 50 lines to 44.1\% for PRs of 3,000 lines
or more (Figure~\ref{fig:fixes:size}).
Feature PRs also require fixes more often than
bug-fix PRs (34.4\% versus 13.5\%).
As agents make it easier to split development work
into small PRs, we ask them to implement features
incrementally.
The fix rate also fell from 22.6\% between May
and August to 15.7\% between September and December
(Figure~\ref{fig:fixes:month}).
Although recent PRs have had less time for bugs
to be discovered, increasingly capable models
may also contribute to this decline.

\vspace{2pt}\noindent\textbf{Root causes.}
Most bugs fall into categories familiar from
human-written code.
Over a quarter result from incorrect assumptions
about external systems (16\%) or other parts of
our codebase (11\%).
Incomplete code changes (15\%) and unhandled edge
cases (12\%) are also common, while 8\% result
from mismatches between intended and implemented
behavior (Table~\ref{tab:fixes}).
These findings motivate our emphasis on system
documentation and clear specifications.
Bugs involving incorrect assumptions about external
systems were fixed a median of 1.4 days after the
original PR, compared with about three weeks for
unhandled edge cases, security vulnerabilities,
and incorrect error handling.

\vspace{2pt}\noindent\textbf{Limitations of testing.}
Although agents write extensive tests, 42\% of
the bugs we fixed were not covered by tests, and
for 7\%, tests used mock components while the
actual components failed.
Another 18\% surfaced only with real traffic,
models, or GPUs, and 12\% arose from environment
differences (development, CI, staging, and production).
We therefore have agents validate changes in
staging with production traffic.

\vspace{2pt}\noindent\textbf{Bug detection.}
Agents help us find bugs through code reviews
and periodic audits, which identified 13\% and
16\% of the bugs we fixed, respectively.
The detection method was unknown for 28\%.
Bugs found during code review were fixed a median
of half a day after the original PR, compared
with 27 days for those discovered through
production or staging incidents and 56 days for
those discovered during unrelated work.

\begin{findingbox}{Pitfalls of developing with agents}
Developing with agents does not eliminate common
software engineering pitfalls.
We keep PRs small, invest in system documentation
and specifications, and validate changes in staging.
In addition to implementing changes, agents help
find bugs through code reviews and periodic audits.
\end{findingbox}

\subsection{Deploying Changes}
\label{sec:release}

\vspace{2pt}\noindent\textbf{Continuous deployment.}
We automatically deploy merged changes to staging, where
they are hardened under a small share of production traffic.
Before each production release, agents review the accumulated
changes and examine staging telemetry to verify intended
behavior, and a maintainer approves the release. Most changes reach staging within a day and
production within a week (Figure~\ref{fig:g5.3:since_merge}).

\vspace{2pt}\noindent{\textbf{Keeping changes reversible.}
As agents iterate faster, we need to detect and recover
from mistakes just as quickly.
We therefore make almost every change reversible
(a two-way door~\cite{bezos2016letter}).
Our staging deployment exposes changes to a small share
of production traffic, limiting the impact of mistakes
while helping us catch the 18\% of bugs that surfaced
only with real traffic. Fast backup and recovery paths 
allow us to undo changes
even after they reach production.
}

\vspace{2pt}\noindent\textbf{Validating serving behavior.}
We have agents validate their changes against telemetry from the running system.
For example, a change intended to disable reasoning
by default passed all repository tests but did not take
effect in production, which we discovered when an agent
examined production telemetry.
The observability infrastructure we built for systems research has become part of our development workflow, letting agents verify their work beyond repository tests.

\vspace{2pt}\noindent\textbf{Configuration management.}
We change operational policies far more often than we deploy software: over approximately two months, we
recorded nearly seven times as many configuration changes
as production deployments, which is why operational configuration lives in the database (\S\ref{sec:guidelines}).
Runtime configuration also helps with failure recovery:
in one instance, we restored model accessibility after
a software defect through configuration changes alone.

\begin{findingbox}{Feedback beyond the development environment}
Delegating development to agents requires infrastructure that gives them feedback, from tests and documentation to telemetry from the running system.
\end{findingbox}

\subsection{Operating with Agents}
\label{sec:maintenance}

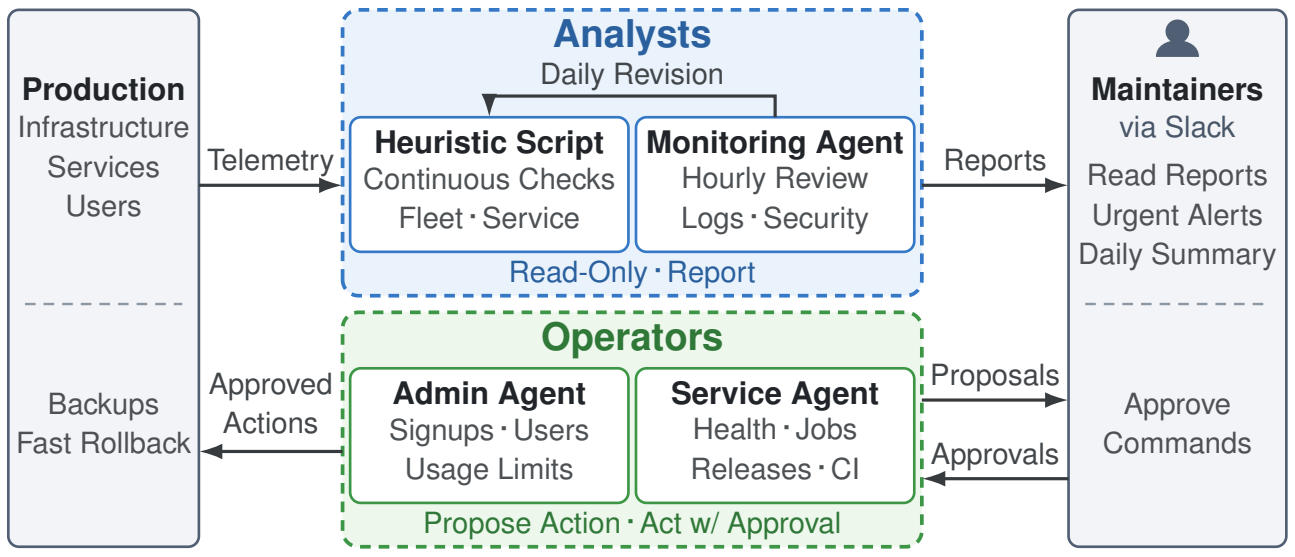
\begin{figure}[!t]
    \centering
    \resizebox{\columnwidth}{!}{\begingroup
\definecolor{vBlue}{RGB}{52,120,198}%
\definecolor{vBlueBg}{RGB}{234,243,252}%
\definecolor{vGreen}{RGB}{60,150,70}%
\definecolor{vGreenBg}{RGB}{237,247,236}%
\definecolor{vSlate}{RGB}{80,95,115}%
\definecolor{vSlateBg}{RGB}{242,244,247}%
\definecolor{vInk}{RGB}{33,37,41}%
\begin{tikzpicture}[
 x=1cm,y=1cm,
 font=\fontfamily{phv}\selectfont\fontsize{6.1}{7.4}\selectfont,
 every node/.style={text=vInk,inner sep=0pt,outer sep=0pt,align=center,
             execute at begin node=\strut,execute at end node=\strut},
 grp/.style={draw=#1,fill=#1Bg,rounded corners=3pt,line width=.7pt,
             dash pattern=on 2pt off 1.5pt},
 comp/.style={draw=#1,fill=white,rounded corners=2pt,line width=.5pt},
 endpoint/.style={draw=vSlate,fill=vSlateBg,rounded corners=2pt,line width=.5pt},
 group title/.style={font=\fontfamily{phv}\selectfont\bfseries\fontsize{8}{9.4}\selectfont},
 hdr/.style={font=\fontfamily{phv}\selectfont\bfseries\fontsize{6.5}{7.9}\selectfont},
 sub/.style={text=vInk!80},
 edge label/.style={text=vInk!85},
 divider/.style={draw=vSlate!65,line width=.45pt,dash pattern=on 2pt off 1.5pt},
 link/.style={draw=vInk!90,line width=.6pt,-{Latex[length=1.55mm,width=1.05mm]}},
]
\draw[endpoint] (.01,.01) rectangle (1.27,3.56);
\node[hdr] at (.64,3.02) {Production};
\node[sub] at (.64,2.49) {Infrastructure\\Services\\Users};
\draw[divider] (.12,1.615)--(1.16,1.615);
\node[sub] at (.64,.79) {Backups\\Fast Rollback};

\draw[endpoint] (7.02,.01) rectangle (8.46,3.56);
\begin{scope}[shift={(7.74,3.29)},scale=.75]
 \fill[vSlate] (0,.17) circle (.105);
 \fill[vSlate] (-.19,-.055) .. controls (-.19,.14) and (.19,.14) .. (.19,-.055) --cycle;
\end{scope}
\node[hdr] at (7.74,3.02) {Maintainers};
\node[sub,text=vSlate!90!black] at (7.74,2.77) {via Slack};
\node[sub] at (7.74,2.17) {Read Reports\\Urgent Alerts\\Daily Summary};
\draw[divider] (7.13,1.615)--(8.35,1.615);
\node[sub] at (7.74,.79) {Approve\\Commands};

\draw[grp=vBlue] (2.22,1.67) rectangle (6.05,3.56);
\draw[grp=vGreen] (2.22,.01) rectangle (6.05,1.56);
\node[group title,text=vBlue!80!black] at (4.135,3.38) {Analysts};
\node[group title,text=vGreen!80!black] at (4.135,1.38) {Operators};

\foreach \xa/\xb/\name/\desc in {
 2.27/4.11/Heuristic Script/{Continuous Checks\\Fleet\,\textperiodcentered\,Service},
 4.16/6.00/Monitoring Agent/{Hourly Review\\Logs\,\textperiodcentered\,Security}}{
 \draw[comp=vBlue] (\xa,1.96) rectangle (\xb,2.85);
 \node[hdr] at ({(\xa+\xb)/2},2.67) {\name};
 \node[sub] at ({(\xa+\xb)/2},2.28) {\desc};
}
\draw[link] (5.08,2.85)--(5.08,2.99)--(3.19,2.99)--(3.19,2.85);
\node[edge label] at (4.135,3.12) {Daily Revision};
\node[text=vBlue!80!black] at (4.135,1.815) {Read-Only\,\textperiodcentered\,Report};

\foreach \xa/\xb/\name/\desc in {
 2.27/4.11/Admin Agent/{Signups\,\textperiodcentered\,Users\\Usage Limits},
 4.16/6.00/Service Agent/{Health\,\textperiodcentered\,Jobs\\Releases\,\textperiodcentered\,CI}}{
 \draw[comp=vGreen] (\xa,.30) rectangle (\xb,1.19);
 \node[hdr] at ({(\xa+\xb)/2},1.01) {\name};
 \node[sub] at ({(\xa+\xb)/2},.62) {\desc};
}
\node[text=vGreen!80!black] at (4.135,.155) {Propose Action\,\textperiodcentered\,Act w/ Approval};

\draw[link] (1.27,2.40)--(2.22,2.40);
\node[edge label] at (1.745,2.55) {Telemetry};
\draw[link] (6.05,2.40)--(7.02,2.40);
\node[edge label] at (6.535,2.55) {Reports};
\draw[link] (6.05,.98)--(7.02,.98);
\node[edge label] at (6.535,1.13) {Proposals};
\draw[link] (7.02,.46)--(6.05,.46);
\node[edge label] at (6.535,.61) {Approvals};
\draw[link] (2.22,.64)--(1.27,.64);
\node[edge label] at (1.745,.92) {Approved\\Actions};
\end{tikzpicture}%
\endgroup%
}
    \caption{Agents reduce the operational workload of
        the service. Analyst agents review operational
        data and refine continuous monitoring checks.
        Operator agents propose actions within explicit
        boundaries and execute them upon maintainer
        approval in Slack.}
    \label{fig:ops-workflow}
\end{figure}

Our service generates far more operational information
than we can regularly examine.
We integrate agents into our day-to-day operations,
primarily through Slack, both to examine this information
and to offload routine operational work
(Figure~\ref{fig:ops-workflow}).

\vspace{2pt}\noindent\textbf{Analyst agents.}
We give analyst agents read-only access to production
to routinely examine operational information, even
when we do not know in advance what to look for.

\smallskip\noindent\textit{System monitoring.}
We rely on scripts for continuous monitoring and on
agents for periodic reviews and diagnosis.
A heuristic script continuously checks the health of
the service and its underlying hardware, sending only
urgent alerts to Slack.
A monitoring agent reviews logs hourly, generates a
daily summary, and revises the script as needed, while
weekly auditors look for problems that develop over
longer timescales.
This division keeps monitoring inexpensive while
allowing the checks to evolve with the system.
Agents also diagnose unexpected serving behavior by
correlating information across the system stack.
For example, when investigating long first-token
latencies, agents identified shortcomings in our load
estimation that motivated changes to our routing
mechanisms.

\smallskip\noindent\textit{User monitoring.}
We use agents to build user profiles from their requests,
updating each profile when the user's daily usage
reaches \$1, \$10, or \$100 (at most three LLM calls
per user per day).
These profiles help us discover interesting use cases,
identify duplicate accounts, and detect abuse, while
informing decisions on usage limits and traffic
prioritization.
Agents write a daily report of user activity to a
private repository and post a digest to Slack.

\smallskip\noindent\textit{Security monitoring.}
We invoke agents to investigate suspicious events
involving administrators and accounts with high usage
limits, e.g.,
sign-ins from unfamiliar addresses or significant
configuration changes.
We also have agents review activity on our servers
every hour, including logins and sensitive commands,
and report signs of tampering to Slack.
These checks have helped us identify several security
incidents, ranging from the compromise of an
administrative API key exposed in a Git commit to
a compromised user's SSH key on one of our nodes.
One limitation is that model safeguards occasionally
flag legitimate security monitoring as potential
misuse, causing reviews to fail.

\vspace{2pt}\noindent\textbf{Operator agents.}
Operator agents investigate operational issues, propose
actions, and execute them upon maintainer approval.
We run two such agents: the admin agent approves
registrations as serving capacity permits, adjusts
usage limits based on user profiles, and suspends
or tags users; the service agent handles service
health, scheduled jobs, releases, and CI.
The admin agent learns from us: we initially performed
these operations ourselves, and the agent examines our
administrative audit log to maintain a playbook of
what we did and why.
Its commands fall into three classes:
(1) read-only commands run freely;
(2) commands that change administrative roles or
passwords or fall outside the administrative API
are prohibited; and
(3) all other commands require maintainer approval
in Slack.
The agent posts the proposed command, its rationale,
and associated risks, and the maintainer approves or
rejects that specific command, which runs once if
approved.
Each approved command includes a rollback plan so
we can quickly undo changes if something goes wrong.

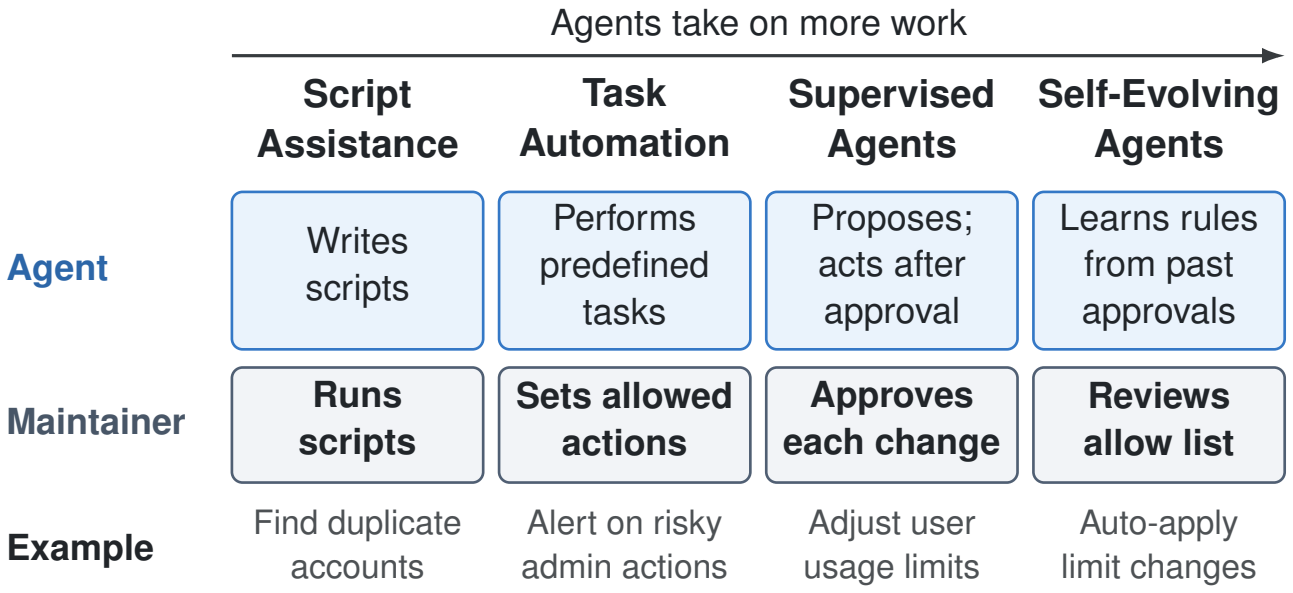
\begin{figure}[!t]
    \centering
    \resizebox{\columnwidth}{!}{\begingroup
\definecolor{vBlue}{RGB}{52,120,198}%
\definecolor{vBlueBg}{RGB}{234,243,252}%
\definecolor{vSlate}{RGB}{80,95,115}%
\definecolor{vSlateBg}{RGB}{242,244,247}%
\definecolor{vInk}{RGB}{33,37,41}%
\begin{tikzpicture}[
  x=1cm,y=1cm,
  font=\fontfamily{phv}\selectfont\fontsize{7.5}{8.8}\selectfont,
  every node/.style={text=vInk,inner sep=0pt,outer sep=0pt,align=center,
              execute at begin node=\strut,execute at end node=\strut},
  hdr/.style={font=\fontfamily{phv}\selectfont\bfseries\fontsize{8}{9.4}\selectfont},
  role/.style={font=\fontfamily{phv}\selectfont\bfseries\fontsize{7.5}{8.8}\selectfont,anchor=west},
  body/.style={},
  maint text/.style={font=\fontfamily{phv}\selectfont\bfseries\fontsize{7.5}{8.8}\selectfont},
  example/.style={font=\fontfamily{phv}\selectfont\fontsize{7}{8.2}\selectfont,text=vInk!80},
  agent/.style={draw=vBlue,fill=vBlueBg,line width=.5pt,rounded corners=2pt},
  maint/.style={draw=vSlate,fill=vSlateBg,line width=.5pt,rounded corners=2pt},
  link/.style={draw=vInk!90,line width=.6pt,-{Latex[length=1.55mm,width=1.05mm]}},
]
\node[body] at (4.98,3.76) {Agents take on more work};
\draw[link] (1.50,3.56)--(8.46,3.56);
\node[role,text=vBlue!85!black] at (.01,2.14) {Agent};
\node[role,text=vSlate!90!black] at (.01,1.12) {Maintainer};
\node[role] at (.01,.29) {Example};
\newcommand{\figDelegationColumn}[6]{%
  \pgfmathsetmacro{\xc}{(#1+#2)/2}%
  \node[hdr] at (\xc,3.10) {#3};
  \draw[agent] (#1,1.62) rectangle (#2,2.66);
  \node[body] at (\xc,2.14) {#4};
  \draw[maint] (#1,.74) rectangle (#2,1.50);
  \node[maint text] at (\xc,1.12) {#5};
  \node[example] at (\xc,.29) {#6};
}
\figDelegationColumn{1.50}{3.16}{Script\\Assistance}
  {Writes\\scripts}{Runs\\scripts}{Find duplicate\\accounts}
\figDelegationColumn{3.265}{4.925}{Task\\Automation}
  {Performs\\predefined\\tasks}{Sets allowed\\actions}{Alert on risky\\admin actions}
\figDelegationColumn{5.03}{6.69}{Supervised\\Agents}
  {Proposes;\\acts after\\approval}{Approves\\each change}{Adjust user\\usage limits}
\figDelegationColumn{6.795}{8.455}{Self-Evolving\\Agents}
  {Learns rules\\from past\\approvals}{Reviews\\allow list}{Auto-apply\\limit changes}
\end{tikzpicture}%
\endgroup%
}
    \caption{Toward self-evolving agents. Agents progressively
    take on more work and learn from maintainer decisions,
    while maintainers retain control over the actions
    agents can take.}
    \label{fig:evolution}
\end{figure}

\vspace{2pt}\noindent\textbf{Toward self-evolving agents.}
As agents become more capable, we move from having
them write scripts and execute predefined workflows
to letting them choose their own actions
(Figure~\ref{fig:evolution}).
As we offload more work to agents, we find ourselves
repeatedly approving similar actions.
This presents an opportunity for agents to learn from
past approvals and mimic maintainer decisions, e.g.,
when to adjust a user's usage limits.
We are now building agents that synthesize policies
from these approvals and propose additions to their
allow lists.
Maintainers periodically review these policies rather
than individual actions, enabling greater agent autonomy
while keeping maintainers in the loop.

\begin{findingbox}{Sifting through operational information}
Agents let us routinely examine large volumes of
operational data and offload routine service operations,
shifting maintainer effort toward validating findings
and approving proposed changes.
Learning from these approvals offers a path toward
more autonomous agents that evolve their own action
policies under maintainer supervision.
\end{findingbox}

\subsection{Failure Handling}
\label{sec:availability}
\label{sec:reliability}

\begin{figure}[!t]
    \centering
    \begin{subfigure}[b]{0.4911\columnwidth}
        \includegraphics[width=\linewidth]{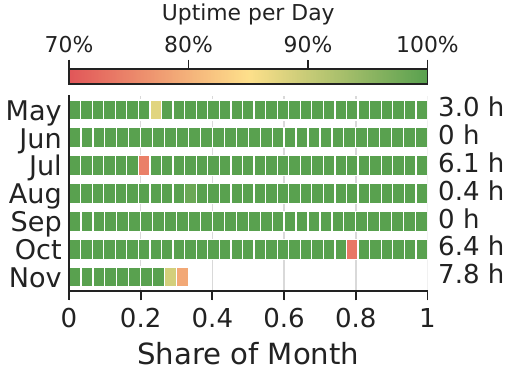}
        \caption{Public uptime}
        \label{fig:g4.1:a}
    \end{subfigure}%
    \hfill%
    \begin{subfigure}[b]{0.4939\columnwidth}
        \includegraphics[width=\linewidth]{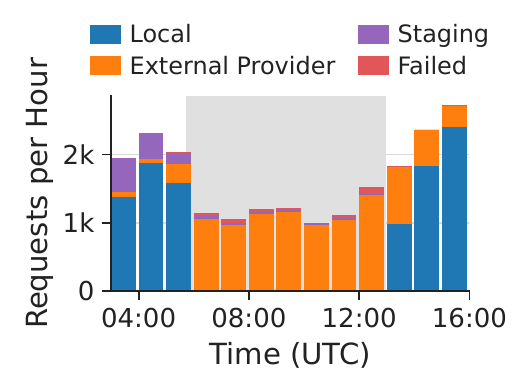}
        \caption{Model failover}
        \label{fig:g4.1:b}
    \end{subfigure}%
    \caption{Failover maintains model availability but can
        mask endpoint failures.
        (a) Public service availability over time.
        (b) Requests served through alternative endpoints during
        a local engine failure.}
    \label{fig:g4.1}
\end{figure}

Given our limited manpower, we seek to minimize both the need for immediate maintainer intervention upon failures and the effort required to continuously monitor the service.

\vspace{2pt}\noindent\textbf{Reducing the need for immediate intervention.}
Rather than requiring maintainers to immediately recover failed serving resources, we rely on model-level failover, redirecting failed requests to staging and external providers. 
Between September 29 and November 7, approximately half of the 21,537 requests whose initial serving paths failed were successfully served through alternative routes.
Over the course of our operation, about 0.4\% of requests failed for service-side reasons, with extended downtime concentrated on a few days (Figure~\ref{fig:g4.1:a}).
However, relying on failover introduces challenges of its own.
Early in our operation, malformed client requests triggered failover and excluded healthy endpoints from routing, unnecessarily reducing serving capacity.
Conversely, successful failover can conceal resource failures: our local GLM-5.3-Flash engine remained unresponsive for 7.2 hours while public probes continued to succeed through failover (Figure~\ref{fig:g4.1:b}), prolonging our reliance on external providers.
These experiences led us to distinguish request failures from resource failures and monitor public model availability and endpoint health independently.

\begin{figure}[!t]
    \centering
    \begin{subfigure}[b]{0.505\columnwidth}
        \includegraphics[width=\linewidth]{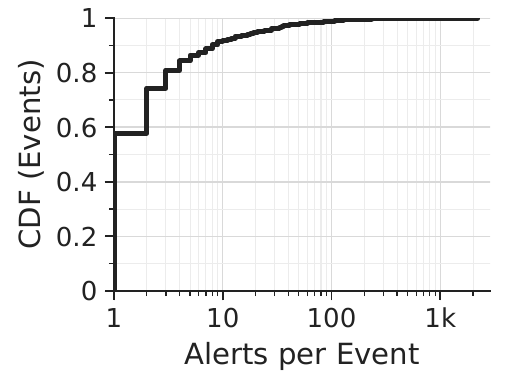}
        \caption{Repeated alerts}
        \label{fig:g5.2:per_event}
    \end{subfigure}%
    \hfill%
    \begin{subfigure}[b]{0.485\columnwidth}
        \includegraphics[width=\linewidth]{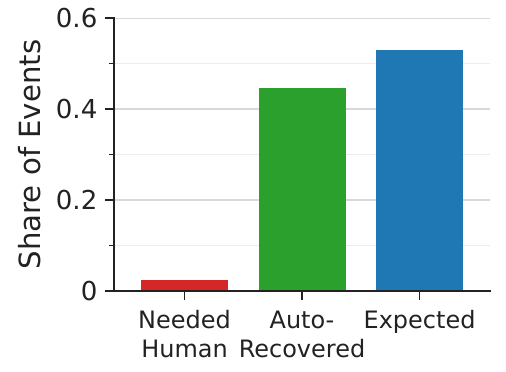}
        \caption{Event outcomes}
        \label{fig:g5.2:outcomes}
    \end{subfigure}%
    \caption{Repeated alerts generate substantial notification
        volume, yet few events require human intervention.
        (a) Distribution of alerts per event.
        (b) Event outcomes.}
    \label{fig:g5.2}
\end{figure}

\vspace{2pt}\noindent\textbf{Reducing the need for active monitoring.}
Although we seek comprehensive visibility into the system, few operational events warrant immediate maintainer attention.
Early in our operation, important alerts were often lost amid repeated notifications of ongoing failures.
Over nearly two months, 5,417 notifications corresponded to 559 distinct events, with a single event accounting for approximately 40\% of all notifications.
Of these events, 44.5\% recovered automatically and 53.0\% reflected expected behavior; only 14 required human intervention (Figure~\ref{fig:g5.2}).
Rather than requiring maintainers to continuously monitor these notifications, we employ agents (\S\ref{sec:maintenance}) to group related alerts into events, track their progression, and assess their operational significance.
Agents periodically summarize transient failures while promptly reporting events that warrant maintainer attention.
We thus distinguish information worth collecting from information that requires human attention.

\vspace{2pt}\noindent\textbf{Maintaining architectural understanding.}
While automatic recovery and AI-assisted monitoring reduce the need for immediate intervention and active monitoring, they do not eliminate the need to understand the system and its dependencies.
For example, because failover operates at the model level, it cannot mask failures of the production gateway itself, which caused two outages of approximately six and eight hours.
Even seemingly minor optimizations can introduce shared failure domains: sharing compiled kernels over a network filesystem reduced engine initialization time, but a filesystem failure rendered both replicas unavailable.
As we delegate more development to agents, we find it increasingly easy to lose sight of such system-wide dependencies.
We therefore find it important to periodically revisit the system architecture and its operational dependencies, as in our monthly system reviews (\S\ref{sec:development}), complementing our automated recovery and monitoring mechanisms.

\begin{findingbox}{Automating operation without losing understanding}
Failover and AI-assisted monitoring reduce the need
for human intervention but can mask underlying failures.
We recommend periodically revisiting the system
architecture and its operational dependencies to maintain
understanding of the system.
\end{findingbox}

\section{Challenges in Serving Agents}
\label{sec:workload-analysis}

\begin{figure}[!t]
    \centering
    \includegraphics[width=0.99\columnwidth]{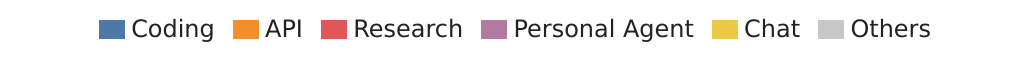}

    \begin{subfigure}[b]{0.3185\columnwidth}
        \includegraphics[width=\linewidth]{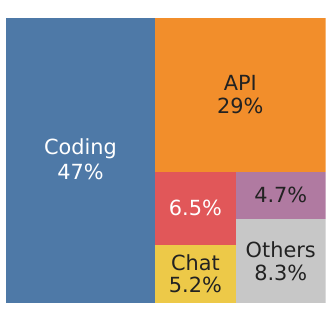}
        \caption{Requests}
        \label{fig:g1.1:e}
    \end{subfigure}%
    \hfill%
    \begin{subfigure}[b]{0.3185\columnwidth}
        \includegraphics[width=\linewidth]{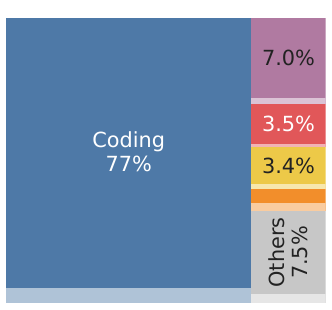}
        \caption{Input}
        \label{fig:apps:input}
    \end{subfigure}%
    \hfill%
    \begin{subfigure}[b]{0.3185\columnwidth}
        \includegraphics[width=\linewidth]{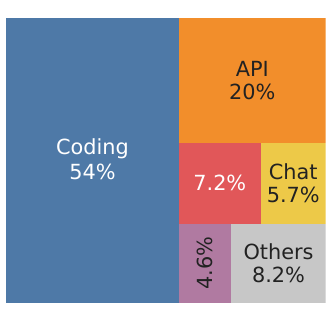}
        \caption{Output}
        \label{fig:apps:output}
    \end{subfigure}%
    \caption{Coding workloads contribute disproportionately
        to token usage.
        (a--c) Application mix by requests, input tokens, and
        output tokens. Lighter shading in (b) denotes uncached
        input.}
    \label{fig:apps}
    \label{fig:workload-characteristics}
    \label{fig:application-mix}
\end{figure}

Agentic applications account for a substantial fraction of
inference demand in \svc{}, with coding workloads alone
accounting for 47\% of requests, 77\% of input tokens,
and 54\% of output tokens among labeled workloads
(Figure~\ref{fig:application-mix}).
Drawing on our full production trace (OpenData) and
infrastructure telemetry (OpenInfra), we identify nine
challenges in serving agents (Table~\ref{tab:challenges})
and discuss their implications for inference system design
and opportunities for closer coordination with agent harnesses.

\begin{table*}[t]
    \centering
    \footnotesize
    \caption{Challenges in serving agents, with evidence from \svc{}.}
    \label{tab:challenges}
    \setlength{\tabcolsep}{4pt}
    \begin{tabular}{@{}>{\raggedright\arraybackslash}p{0.22\textwidth}>{\raggedright\arraybackslash}p{0.48\textwidth}>{\raggedright\arraybackslash}p{0.25\textwidth}@{}}
    \toprule
    \textbf{Challenge} & \textbf{Observation} & \textbf{Implication} \\
    \midrule
    \multicolumn{3}{@{}l}{\textit{Agent workloads (\S\ref{sec:llm-workloads})}} \\
    C1: Long contexts, small prefills & Coding vs.\ API: 100$\times$ median context, similar uncached input & Track prefill load and context size \\
    C2: Transient bursts & 97\% of large prefill bursts last less than 6\,min & Use elastic capacity \\
    C3: Reuse at two timescales & Hits recur within seconds; blocks remain useful for months & Retain KV state selectively \\
    C4: Context mutation breaks reuse & Context mutations in 0.77\% of requests account for 14.6\% of uncached input & Expose session lifecycle hints\\
    \midrule
    \multicolumn{3}{@{}l}{\textit{Serving agents (\S\ref{sec:performance})}} \\
    C5: Cache affinity vs.\ load balancing & API-key affinity sends 32\% of requests to an endpoint with 1\% weight & Make affinity load-aware\\
    C6: KV capacity under agent load & GPU-only caches suffer metastable failures; host caches relieve pressure & Provision compute and cache jointly \\
    C7: Absorbing bursts & Offloading 6.1\% of requests reduces local P99 TPOT from 78 to 26\,ms & Offload selectively \\
    C8: Provider heterogeneity & KV retention varies from 15\,min to over 1\,h; serving rates fluctuate & Cache- and performance-aware routing \\
    C9: Protocol heterogeneity & Protocol translation and output buffering affect routing & Handle provider-specific semantics \\
    \bottomrule
    \end{tabular}
\end{table*}

\subsection{Trace Overview}
\label{sec:trace}

\vspace{2pt}\noindent\textbf{Production workloads (OpenData).}
We collected production inference traffic from April 28 to November 7, 2026 (194 days),\footnote{All users consent to the collection and sharing of anonymized workload data for research purposes upon registration. This study has been approved by our institution's Institutional Review Board (IRB).} comprising 15.5 million requests across 27 models and 11 inference providers, totaling 1.45 trillion input and output tokens. For each request, we record its arrival and completion timestamps, anonymized account identifier, model, external provider, input, output, and cached token counts, and TTFT. To facilitate the characterization of inference workloads, we also provide application labels and hashed representations of input prompts. We use an LLM to classify requests by application category, aiming to provide a rough characterization of application behavior. To preserve user privacy while enabling studies of prefix sharing and reuse, we represent input prompts as sequences of salted and remapped 16-token block hashes~\cite{mooncake}.

\vspace{2pt}\noindent\textbf{Infrastructure telemetry (OpenInfra).}
We collect telemetry from a subset of our local
inference infrastructure, spanning NVIDIA H200,
RTX PRO 6000 Blackwell Max-Q GPUs, and DGX Spark systems.
We sample GPU and host resource utilization,
power consumption, and inference-engine statistics
at one-second intervals.
The latter include running and queued requests,
prefill and decode throughput, KV-cache occupancy
and hits across memory tiers, and serving latency.
We also sample request events from inference-engine
logs to examine individual request execution.
OpenInfra comprises 4.6 million GPU measurements,
1.9 million host measurements, 2.8 million inference-engine
measurements, and 1.7 million sampled engine request events.

\vspace{2pt}\noindent\textbf{Agents in the trace.}
Pi, OpenCode, Hermes, Codex, and Claude Code are the
most widely used agent clients in our trace, together
accounting for about three quarters of requests
from identifiable agent clients (Figure~\ref{fig:g1.1:agents}).

\subsection{Agent Workloads}
\label{sec:llm-workloads}

\begin{figure}[t]
    \centering
    \begin{subfigure}[b]{1\columnwidth}
        \includegraphics[width=\linewidth]{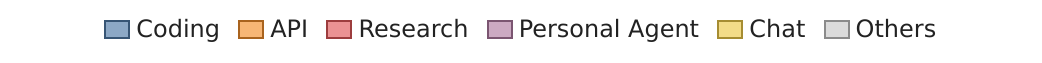}
    \end{subfigure}%
    \par
    \begin{subfigure}[b]{0.3454\columnwidth}
        \includegraphics[width=\linewidth]{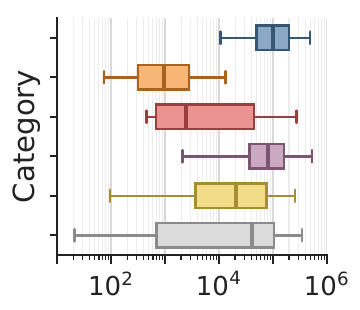}
        \caption{Input tokens}
        \label{fig:g1.5:input}
    \end{subfigure}%
    \hfill%
    \begin{subfigure}[b]{0.3223\columnwidth}
        \includegraphics[width=\linewidth]{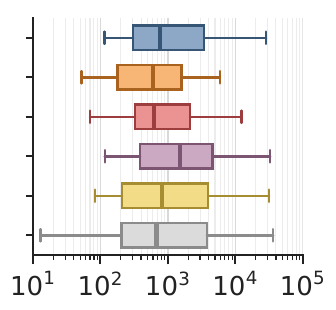}
        \caption{Uncached input}
        \label{fig:g1.5:uncached}
    \end{subfigure}%
    \hfill%
    \begin{subfigure}[b]{0.3223\columnwidth}
        \includegraphics[width=\linewidth]{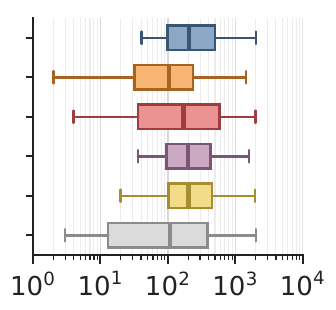}
        \caption{Output tokens}
        \label{fig:g1.5:output}
    \end{subfigure}%
    \caption{Agents carry long contexts but require relatively
        small prefills.
        (a--c) Token distributions across application categories
        for total input, uncached input, and output.}
    \label{fig:g1.5}
    \label{fig:application-tokens}
\end{figure}

\vspace{2pt}\noindent\textbf{C1: Long contexts, small prefills.}
While coding workloads account for only 1.6$\times$ as many
requests as programmatic API workloads, they account for
43$\times$ as many input tokens (Figure~\ref{fig:application-mix}),
since agents accumulate context over time.
The median input length of coding requests is 100$\times$
that of API requests (100K vs.\ 1K tokens), yet their median
uncached input lengths are comparable (below 800 tokens
for both), and output lengths vary considerably less
(Figure~\ref{fig:application-tokens}).
Across our trace, 93.4\% of input tokens are cached.
Nevertheless, long contexts remain challenging to serve:
cache misses can incur expensive cold prefills, while
even fully cached contexts occupy considerable KV-cache
capacity. Estimating engine load therefore requires
accounting for both uncached input and memory pressure. Accordingly, we estimate engine load based on outstanding
uncached input tokens rather than request counts and
admit at most one request with more than 200K uncached
input tokens per endpoint at a time.

\begin{findingbox}
    {Rethinking request size}
    Serving systems should track both uncached input, which drives prefill load, and total context, which drives memory and decode costs. 
\end{findingbox}

\begin{figure}[!t]
    \centering
    \begin{subfigure}[b]{1\columnwidth}
        \includegraphics[width=\linewidth]{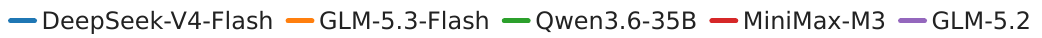}
    \end{subfigure}%
    \par
    \begin{subfigure}[b]{0.3799\columnwidth}
        \includegraphics[width=\linewidth]{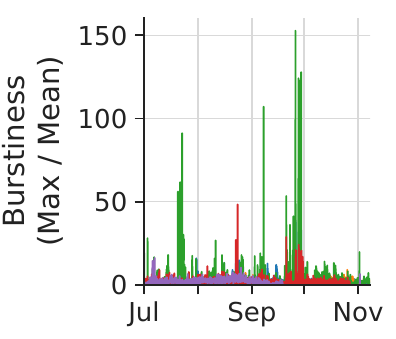}
        \caption{Requests}
        \label{fig:g1.6:request}
    \end{subfigure}%
    \hfill%
    \begin{subfigure}[b]{0.305\columnwidth}
        \includegraphics[width=\linewidth]{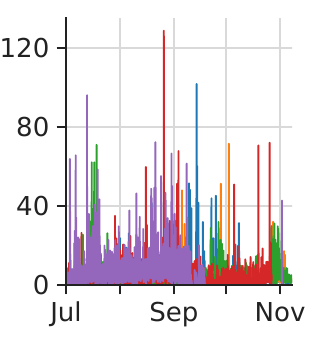}
        \caption{Prefill}
        \label{fig:g1.6:prefill}
    \end{subfigure}%
    \hfill%
    \begin{subfigure}[b]{0.305\columnwidth}
        \includegraphics[width=\linewidth]{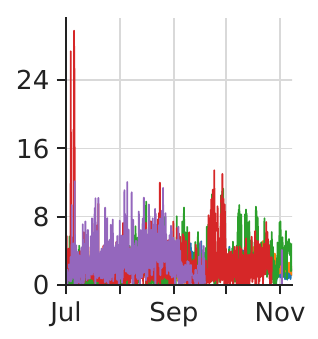}
        \caption{Decode}
        \label{fig:g1.6:decode}
    \end{subfigure}%
    \caption{Request arrivals and prefill demand are
        considerably more bursty than decode demand.
        (a--c) Minute-scale burstiness of request arrivals,
        prefill demand, and decode demand across popular models.}
    \label{fig:g1.6}
    \label{fig:burstiness}
\end{figure}

\vspace{2pt}\noindent\textbf{C2: Transient bursts.}
Agents alternate between inference and external
execution, generating intermittent demand. Even with
substantial prefix reuse, their long contexts can
give rise to large, transient bursts in prefill demand due to misses or context mutation (C4). We characterize minute-scale variability across our five
most-used models by comparing the peak minute within
each hour with the model's mean over active minutes.
We estimate prefill and decode demand by distributing
uncached input tokens over TTFT and output tokens over
the remaining response time, respectively.
Request arrivals and prefill demand occasionally exceed
100$\times$ their means, while decode demand fluctuates
considerably less (Figure~\ref{fig:burstiness}).
Despite their magnitude, these bursts are short-lived.
Defining a burst as consecutive minutes in which arriving
uncached input exceeds ten times the model's mean over
active minutes, we find that 77\% of bursts last only one
minute and 97\% last less than six minutes, approximately
the time required to initialize an inference engine in our
deployment (with compiled kernels cached).
Provisioning GPUs for peak demand would leave much of
the capacity idle, while starting additional engines in
response to bursts would often be too late.
This motivates adapting serving capacity at the request
level rather than the engine level. We achieve this by
selectively offloading requests to external providers
(\S\ref{sec:nimbus}, \S\ref{sec:performance}).

\vspace{2pt}\noindent\textbf{C3: Reuse at two timescales.}
To characterize prefix reuse, we replay our production
workloads against an unlimited-capacity cache for each
model using hashed prompt blocks. We examine reuse
intervals (time between successive accesses) and block
lifespans (time between first insertion and last hit).
Half of all hits occur within 2.3 seconds and 98\% within
five minutes of the previous access, suggesting that
recency-based eviction can capture most reuse opportunities
given sufficient cache capacity. The time since a block's
last access at eviction could thus serve as an indicator
of cache pressure to guide admission control. Despite these short reuse intervals, roughly half of all
hits come from blocks with lifespans exceeding 100 minutes,
with some remaining useful for months. Yet 45\% of distinct
blocks are never reused, motivating selective admission
to persistent storage. Prompt roles also offer a useful signal: system prompts constitute only 3\% of distinct blocks but
account for 13\% of hits and dominate long-term reuse.
We also observe reuse of system prompts and tool definitions
across accounts, reflecting the adoption of common agent
harnesses. This motivates retaining shared application
context in persistent storage and colocating workloads
from similar harnesses to exploit cross-user
prefix reuse.

\vspace{2pt}\noindent\textbf{C4: Context mutation breaks reuse.}
To understand what causes large prefills, we examine
requests with at least 500K uncached input tokens.
As expected, misses on previously cached prefixes account
for the majority (63\%) of these requests, often when
agents resume sessions after long idle periods.
The cached fraction of input tokens drops from over 93\%
for inter-request gaps under five minutes to roughly 40\%
for gaps between 30 minutes and three hours.
More surprisingly, another 33\% of these requests
result from agents mutating their contexts, e.g.,
changing system prompts, overwriting tool results,
or compacting execution histories.
Across our trace, such context mutations occur in
only 0.77\% of requests but account for 14.6\% of all
uncached input tokens.
Beyond recomputation, context mutations can orphan
large numbers of KV blocks that will never be reused. 
This resembles a memory leak: harnesses implicitly
allocate KV state but have no mechanism to release it, motivating harness-engine codesign.

\begin{figure}[!t]
    \centering
    \begin{subfigure}[b]{1\columnwidth}
        \includegraphics[width=\linewidth]{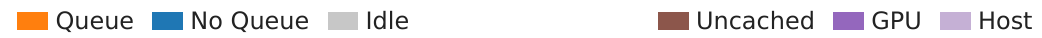}
    \end{subfigure}%

    \begin{subfigure}[b]{0.33\columnwidth}
        \includegraphics[width=\linewidth]{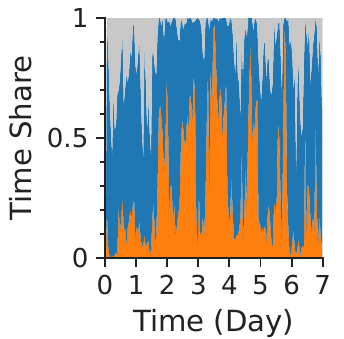}
        \caption{Serving activity}
        \label{fig:g2.3:states}
    \end{subfigure}%
    \hfill%
    \begin{subfigure}[b]{0.33\columnwidth}
        \includegraphics[width=\linewidth]{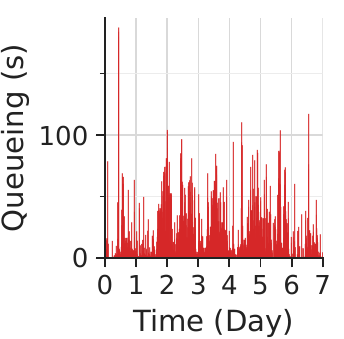}
        \caption{Queueing delay}
        \label{fig:g2.3:queueing}
    \end{subfigure}%
    \hfill%
    \begin{subfigure}[b]{0.33\columnwidth}
        \includegraphics[width=\linewidth]{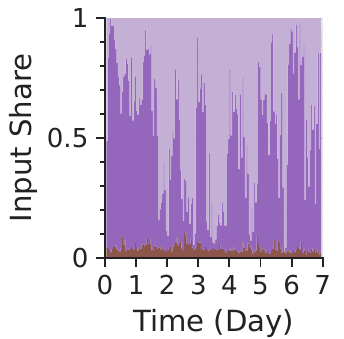}
        \caption{Input by tier}
        \label{fig:g2.3:inputs}
    \end{subfigure}%
    \caption{Requests experience substantial queueing despite
        recurring idle periods, while host memory serves a large
        fraction of input tokens.
        (a--c) Serving activity, queueing delay, and
        input token breakdown by cache tier over one
        week of local serving.}
    \label{fig:g2.3}
\end{figure}

\begin{findingbox}
    {Beyond recency-based KV-cache management}
    While recency captures most near-term reuse, it
    cannot distinguish long-lived reusable KV blocks
    from dead blocks.
    Inference engines could combine historical reuse
    patterns with lifecycle hints from agent harnesses
    to guide KV-cache admission, retention, and
    reclamation. Conversely, engines could expose
    request-level serving costs, which harnesses
    could leverage to make cost-aware context
    management decisions.
\end{findingbox}
\vspace{-0.5pt}

\subsection{Serving Agents}
\label{sec:telemetry}
\label{sec:performance}
\label{sec:serving-performance}
\label{sec:placement}

\vspace{2pt}\noindent\textbf{C5: Cache affinity vs.\ load balancing.}
To exploit prefix reuse across successive agent requests,
the gateway maintains affinity between each caller and
its last-used endpoint for a model using a five-minute
sliding window.
However, preserving prefix locality can lead to substantial
load imbalance: in one instance, an endpoint assigned
only 1\% of the routing weight served 32\% of requests.
We therefore allow requests to bypass affinity when
the pinned endpoint has more than 150K tokens of
outstanding prefill and return to it as the backlog drains.
Pin lifetimes are also bounded to allow routing weight changes to take effect. 
These experiences motivate affinity policies that account for both cached state and serving load, rather than rigidly pinning workloads to endpoints.

\vspace{2pt}\noindent\textbf{C6: KV capacity under agent load.}
Through OpenInfra, we examine one week of serving activity
on our GLM-5.3-Flash engine with \nimbus{}
disabled. Despite recurring idle
periods, requests occasionally queue for over 100 seconds (Figure~\ref{fig:g2.3:states}--\subref{fig:g2.3:queueing}).
Early in our operation, when KV caching was limited to GPU
memory, we frequently encountered metastable failures~\cite{bronson2021metastable,huang2022metastable}.
Under high load, running requests displaced reusable
prefixes from the cache. The resulting cold prefills
stalled ongoing decoding, prolonging request residency
and further increasing cache pressure. The engine thus
struggled to recover even after the initial burst subsided. Extending the KV cache to host memory~\cite{xie2026strata}
greatly alleviated this problem, with more than half of
the input tokens served from host-resident KV state during
the period shown (Figure~\ref{fig:g2.3:inputs}). 
Hierarchical caching thus accommodates a larger working set without additional GPUs. 
However, increasing cache capacity alone does not prevent thrashing under high concurrency. 
Admission and scheduling decisions should account for not only the resources required by incoming requests, but also the cost of displacing cached state useful to ongoing workloads.

\begin{figure}[!t]
    \centering
    \begin{subfigure}[b]{1\columnwidth}
        \includegraphics[width=\linewidth]{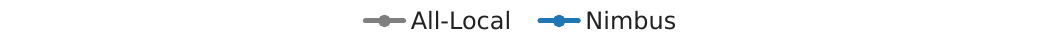}
    \end{subfigure}%

    \begin{subfigure}[b]{0.33\columnwidth}
        \includegraphics[width=\linewidth]{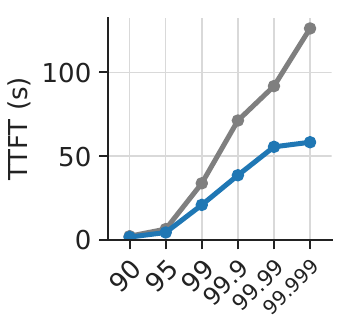}
        \caption{TTFT percentile}
        \label{fig:nimbus:ttft}
    \end{subfigure}%
    \hfill%
    \begin{subfigure}[b]{0.33\columnwidth}
        \includegraphics[width=\linewidth]{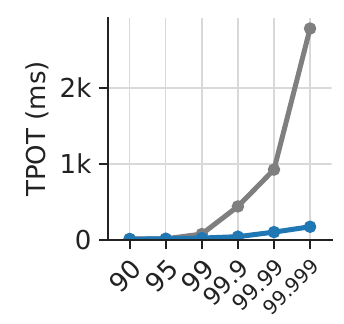}
        \caption{TPOT percentile}
        \label{fig:nimbus:tpot}
    \end{subfigure}%
    \hfill%
    \begin{subfigure}[b]{0.33\columnwidth}
        \includegraphics[width=\linewidth]{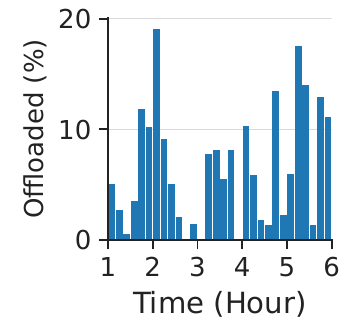}
        \caption{Offload rate}
        \label{fig:nimbus:offloaded}
    \end{subfigure}%
    \caption{Selective offloading substantially reduces local
        tail latency.
        (a--b) TTFT and TPOT percentiles with all-local
        and \nimbus{} serving under production traffic. 
        (c) Offload rate per ten-minute interval over six hours.}
        \vspace{-0.5em}
    \label{fig:nimbus}
\end{figure}

\vspace{2pt}\noindent\textbf{C7: Absorbing bursts.}
We compare the performance of our
GLM-5.3-Flash engine with and without \nimbus{} (\S\ref{sec:nimbus}) over two
consecutive 24-hour periods of production traffic (Figure~\ref{fig:nimbus}).
Offloading just 6.1\% of requests substantially reduces
local tail latency. P99 TTFT drops from 34 to 21 seconds,
while P99 and P99.9 TPOT drop from 78 to 26\,ms and
441 to 44\,ms, respectively. 
The offload rate varies from 0 to 19\% across ten-minute intervals (Figure~\ref{fig:nimbus:offloaded}), illustrating how external capacity can absorb transient demand. 
However, deciding whether to delay or offload a request requires understanding its latency requirements. 
Agent sessions alternate between human-interactive and autonomous activities, which existing inference interfaces do not readily distinguish. 
Application-provided deadlines could help serving systems prioritize latency-sensitive requests while accommodating delay-tolerant workloads using spare capacity.

\begin{findingbox}{Elastic compute and cache capacity}
Provision compute and KV-cache capacity jointly:
insufficient cache capacity amplifies compute demand
and destabilizes serving under load. Hierarchical caching
expands local capacity without additional GPUs, while
offloading to external providers can absorb demand
bursts and reduce tail latency at modest additional cost.
\end{findingbox}

\begin{figure}[!t]
    \centering
    \begin{subfigure}[b]{1\columnwidth}
        \includegraphics[width=\linewidth]{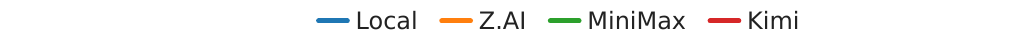}
    \end{subfigure}%

    \begin{subfigure}[b]{0.2772\columnwidth}
        \includegraphics[width=\linewidth]{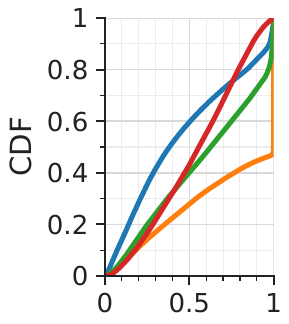}
        \caption{TTFT fraction}
        \label{fig:g2.1:d}
    \end{subfigure}%
    \hfill%
    \begin{subfigure}[b]{0.3521\columnwidth}
        \includegraphics[width=\linewidth]{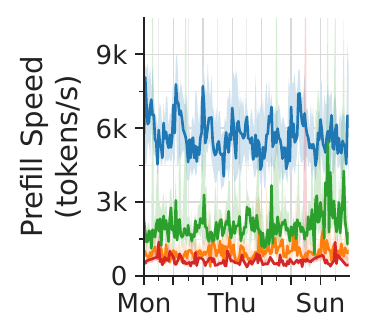}
        \caption{Prefill delivery rate}
        \label{fig:g2.1:prefill}
    \end{subfigure}%
    \hfill%
    \begin{subfigure}[b]{0.3607\columnwidth}
        \includegraphics[width=\linewidth]{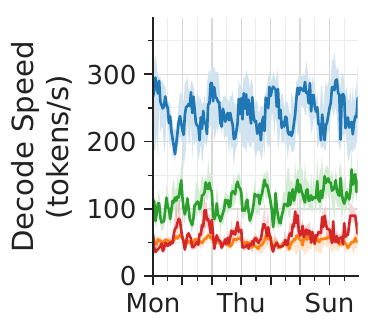}
        \caption{Output delivery rate}
        \label{fig:g2.1:e}
    \end{subfigure}%
    \caption{Serving performance varies across providers
        and over time.
        (a) Fraction of end-to-end latency spent in TTFT.
        (b--c) Prefill and output delivery rates over time,
        as measured by the gateway.}
    \label{fig:g2.1}
\end{figure}

\vspace{2pt}\noindent\textbf{C8: Provider heterogeneity.}
Despite compatible APIs, providers exhibit different
latency and caching behavior. TTFT accounts for a larger
fraction of end-to-end latency for external than local
requests (Figure~\ref{fig:g2.1:d}). For about half of Z.AI
requests, TTFT accounts for nearly all latency, suggesting
output buffering.
KV-cache retention varies from 15 minutes to over an hour,
with no clear cutoff for some providers. Agent sessions
may outlive these retention windows due to long user idle periods, incurring cold prefills upon resumption.
Prefill and token delivery rates also vary across providers
and over time (Figure~\ref{fig:g2.1:prefill}--\subref{fig:g2.1:e}).
These differences motivate provider-aware routing that
accounts for both serving performance and cache retention.

\vspace{2pt}\noindent\textbf{C9: Protocol heterogeneity.}
Hybrid serving assumes that providers serving the same
model are interchangeable. However, providers differ in
their handling of tool calls, reasoning controls, and
streaming. Our gateway must normalize these differences:
repair malformed tool-call arguments, enforce tool-call
ordering constraints, map reasoning effort across APIs,
and disable reasoning unless explicitly requested
(\S\ref{sec:release}).
Moreover, buffering of reasoning or tool-call output
by providers or protocol adapters can make healthy
endpoints appear stalled, interfering with our routing
algorithm and triggering unnecessary offloading.

\begin{findingbox}{Beyond API compatibility}
Gateways and other clients of inference providers should not assume interchangeable serving behavior
across providers. They should pay attention to differences in
serving performance and KV-cache retention, and handle
provider-specific protocol semantics.
\end{findingbox}

\section{Open Software, Data, and Infrastructure}
\label{sec:distributions}
\label{sec:discussion}
\label{sec:lessons}
\vspace{2pt}\noindent\textbf{Open-source serving infrastructure.}
\svc{} is one of several distributions of the open-source \sys{}, each with its own resources, model catalog, and access policies. A distribution for a class served 200 billion tokens over one semester of student assignments, an internal research deployment has served more than 20 million requests, and companies run \sys{} in public-facing services.
This paper covers only the public service; the workloads of the other distributions are not part of the data we release.

\begin{figure}[t]
\centering
\vspace{0.8em}
\definecolor{vBlue}{RGB}{52,120,198}   \definecolor{vBlueBg}{RGB}{234,243,252}
\definecolor{vGreen}{RGB}{60,150,70}   \definecolor{vGreenBg}{RGB}{237,247,236}
\definecolor{vSlate}{RGB}{80,95,115}   \definecolor{vSlateBg}{RGB}{240,243,248}
\definecolor{vInk}{RGB}{33,37,41}
\begin{tikzpicture}[
  font=\fontfamily{phv}\selectfont\footnotesize\color{vInk},
  grp/.style={draw=#1, dashed, line width=0.7pt, rounded corners=3pt,
              fill=#1Bg, dash pattern=on 2pt off 1.5pt,
              minimum width=82mm, minimum height=10mm, inner sep=0pt},
  comp/.style={draw=#1, line width=0.5pt, rounded corners=2pt, fill=white,
               align=center, minimum width=27mm, minimum height=7.5mm, inner sep=1pt},
  hdr/.style={font=\fontfamily{phv}\selectfont\scriptsize\bfseries, align=left,
              anchor=west, inner sep=0pt},
]
\node[grp=vBlue]  at (0, 5.5mm) {};
\node[grp=vGreen] at (0,-5.5mm) {};
\node[hdr, text=vBlue!80!black]  at (-39.5mm, 5.5mm) {Broadening\\access to AI};
\node[hdr, text=vGreen!75!black] at (-39.5mm,-5.5mm) {Advancing efficient\\LLM serving};

\node[comp=vBlue]  at (-1.5mm, 5.5mm) {\textbf{\svc}\\[-0.2ex]{\scriptsize\color{vInk!75}Free inference API}};
\node[comp=vBlue]  at (26.5mm, 5.5mm) {\textbf{\sys}\\[-0.2ex]{\scriptsize\color{vInk!75}Open-source software}};
\node[comp=vGreen] at (-1.5mm,-5.5mm) {\textbf{OpenData}\\[-0.2ex]{\scriptsize\color{vInk!75}Production workloads}};
\node[comp=vGreen] at (26.5mm,-5.5mm) {\textbf{OpenInfra}\\[-0.2ex]{\scriptsize\color{vInk!75}Infrastructure telemetry}};

\end{tikzpicture}%
\caption{\svc{} connects broadening access to AI
    with advancing LLM serving research through open-source
    software, production workloads, and infrastructure telemetry.}
\label{fig:vision}
\end{figure}
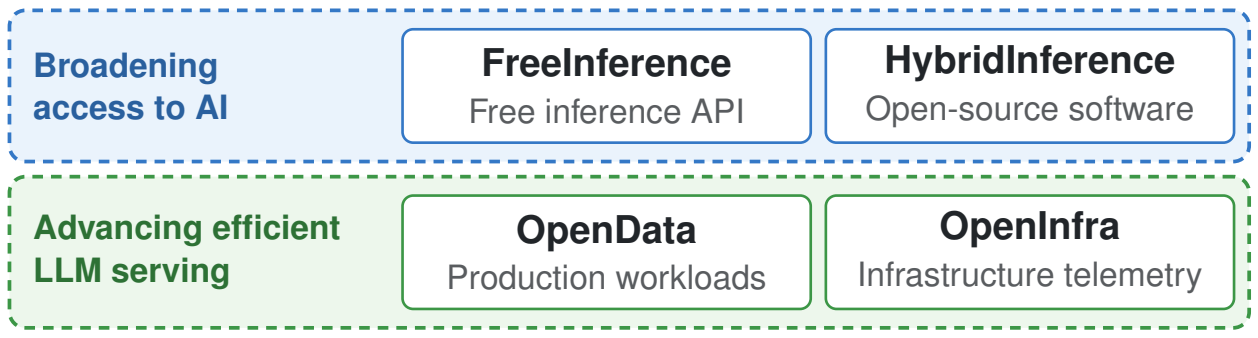

\vspace{2pt}\noindent\textbf{Opening workloads and infrastructure.}
Operating \svc{} yields two resources for research: requests from real applications, collected in OpenData, and measurements of the infrastructure serving them, collected in OpenInfra (\S\ref{sec:trace}).
We will release both datasets, together with their schemas and documentation.
Table~\ref{tab:trace-comparison} compares them with existing public LLM serving traces, and Tables~\ref{tab:opendata} and~\ref{tab:openinfra} list their fields.
Together with the open-source software, they form a foundation for an open observability platform for inference systems research (Figure~\ref{fig:vision}).

\begin{compacttable}
    \caption{Comparison of LLM serving traces.
    Our dataset combines substantial token usage with rich workload
    information and infrastructure telemetry.
    T: infrastructure telemetry; B: hashed blocks; U: user account;
    A: application category; M: model; L: request latency.}
    \label{tab:trace-comparison}

    \begin{tabular}{lcccccccc}
    \toprule
        \textbf{Trace} & \textbf{Span} & \textbf{Tokens} &
        \textbf{T} & \textbf{B} & \textbf{U} &
        \textbf{A} & \textbf{M} & \textbf{L} \\
    \midrule
        OpenTela~\cite{opentela} & 16 months & 15B
        & & \checkmark &  &  & \checkmark & \checkmark \\
        Chutes~\cite{year-llm-serving} & 12 months & 38.3T
        & &  & \checkmark &  & \checkmark & \checkmark \\
        BurstGPT~\cite{burstgpt} & 7 months & 4B
        & &  &  & \checkmark & \checkmark & \checkmark \\
        PublicAI~\cite{where-time-goes} & 5 months & 605M
        & &  &  &  & \checkmark & \checkmark \\
        Qwen-Bailian~\cite{wang-kvcache} & 2 hours & 600M
        & & \checkmark &  & \checkmark &  & \\
        Mooncake~\cite{mooncake} & 1 hour & 356M
        & & \checkmark &  &  &  & \\
        Azure~\cite{splitwise,dynamollm} & 1 week & 70B
        & &  &  &  &  & \\
    \midrule
        \textbf{\svc{} (ours)} & 6 months & \textbf{1.45T}
        & \checkmark & \checkmark & \checkmark
        & \checkmark & \checkmark & \checkmark \\
    \bottomrule
    \end{tabular}
\end{compacttable}

\suppressfloats[t]
\begin{compacttable}
    \caption{Fields in OpenData.}
    \label{tab:opendata}
    \begin{tabular}{lp{0.80\columnwidth}}
        \toprule
        \textbf{Category} & \textbf{Fields} \\
        \midrule
        Request &
        Arrival and completion timestamps; anonymized
        account ID; model; provider; application category \\
        \addlinespace[2pt]
        Tokens &
        Input, output, and cached token counts \\
        \addlinespace[2pt]
        Latency &
        Time to first token (TTFT) \\
        \addlinespace[2pt]
        Prompt &
        Salted 16-token block hashes \\
        \bottomrule
    \end{tabular}

    \vspace{0.4em}
    \caption{Fields in OpenInfra.}
    \label{tab:openinfra}
    \begin{tabular}{lp{0.80\columnwidth}}
        \toprule
        \textbf{Category} & \textbf{Fields} \\
        \midrule
        GPU &
        Power, utilization, memory usage, temperature,
        compute and memory activity, interconnect
        throughput \\
        \addlinespace[2pt]
        Host &
        CPU utilization, load average, memory and
        swap usage \\
        \addlinespace[2pt]
        Engine &
        KV-cache usage, cache traffic, and prefix-cache
        hit rate; running and queued requests and
        serving latency; prefill and decode throughput \\
        \bottomrule
    \end{tabular}
\end{compacttable}

\section{Related Work}
\label{sec:related}
\vspace{2pt}\noindent\textbf{LLM serving efficiency.}
Prior work improves LLM serving efficiency through
batching and scheduling~\cite{orca,sarathi},
memory management~\cite{vllm},
prefill-decode disaggregation~\cite{distserve,mooncake},
and KV-cache management and reuse~\cite{sglang,cacheblend,lmcache,xie2026strata}.
Other work explores dynamic request migration~\cite{llumnix},
model selection~\cite{frugalgpt,routellm}, and routing
across external providers~\cite{tian2027routewise}.
Through \svc{}, we collect realistic
inference workloads to inform the design and evaluation
of these systems.

\vspace{2pt}\noindent\textbf{Inference infrastructure.}
Prior work explores efficient LLM serving on heterogeneous
and decentralized computing resources~\cite{petals,hexgen,helix,thunderserve}.
SkyPilot~\cite{skypilot} abstracts resource management
across clouds, while SkyServe~\cite{skyserve} supports
model serving on transient cloud resources.
Recent efforts also seek to broaden access to LLMs.
OpenTela~\cite{opentela} pools HPC resources across institutions to serve inference to researchers. PublicAI provides public access to open models, and recent work characterizes its production workloads and serving performance~\cite{where-time-goes}.
We share this goal and make inference widely accessible by pooling diverse resources. 
Like existing inference gateways~\cite{litellm,portkey,openrouter},
\sys{} provides a common interface across external providers
and local engines.

\vspace{2pt}\noindent\textbf{Research infrastructure.}
Research testbeds such as PlanetLab, CloudLab, and
Chameleon~\cite{planetlab,cloudlab,chameleon} pool
computing resources to broaden access and support
systems research. Shared ML clusters on campus~\cite{sing} face similar concerns of resource sharing and operational efficiency.
Our work shares these motivations, but provides inference
as a service rather than direct access to computing
hardware. Beyond releasing workloads and telemetry, we envision \svc{} as a testbed where researchers can evaluate new serving algorithms in situ while using the service for their own research.

\section{Conclusion}
\label{sec:conclusion}

We presented our experience developing and operating \svc{}, a free public inference service that combines local engines with elastic external serving capacity to balance cost and latency. Our experience shows how simplicity-oriented system design and AI-assisted development and operation enable a small team to sustain the service, while shifting maintainer effort toward behavioral specification, system-wide reasoning, and architectural decisions. Operating \svc{} also highlights the challenges of serving agentic workloads, whose long contexts, extensive prefix reuse, and bursty demand motivate cache-aware serving mechanisms and closer coordination between agent harnesses and inference systems. By openly sharing our software, production workloads, and infrastructure telemetry, we hope to advance research toward more efficient, sustainable, and accessible inference.

\bibliographystyle{plain}
\bibliography{main}

@inproceedings{vllm,
  author    = {Kwon, Woosuk and Li, Zhuohan and Zhuang, Siyuan and Sheng, Ying and Zheng, Lianmin and
              Yu, Cody Hao and Gonzalez, Joseph and Zhang, Hao and Stoica, Ion},
  title     = {Efficient Memory Management for Large Language Model Serving with {PagedAttention}},
  booktitle = {Proceedings of the 29th Symposium on Operating Systems Principles},
  pages     = {611--626},
  year      = {2023},
  doi       = {10.1145/3600006.3613165},
  url       = {https://doi.org/10.1145/3600006.3613165}
}

@inproceedings{sglang,
  author    = {Zheng, Lianmin and Yin, Liangsheng and Xie, Zhiqiang and Sun, Chuyue and Huang, Jeff and
              Yu, Cody and Cao, Shiyi and Kozyrakis, Christos and Stoica, Ion and Gonzalez, Joseph and
              Barrett, Clark and Sheng, Ying},
  title     = {{SGLang}: Efficient Execution of Structured Language Model Programs},
  booktitle = {Advances in Neural Information Processing Systems 37},
  pages     = {62557--62583},
  year      = {2024},
  doi       = {10.52202/079017-2000},
  url       = {https://doi.org/10.52202/079017-2000}
}

@inproceedings{tian2027routewise,
  title     = {{RouteWise}: Latency--Cost Optimization for Multi-Provider {LLM} Routing},
  author    = {Muxin Tian and Haoran Ni and Yiyan Zhai and Yangsun Park and Juncheng Yang},
  booktitle = {22nd European Conference on Computer Systems (EuroSys '27), April 19--23, 2027, Rabat, Morocco},
  year      = {2027},
  month     = apr,
  publisher = {Association for Computing Machinery},
  doi       = {10.1145/3842654.3848534},
  isbn      = {979-8-4007-2971-3},
  url       = {https://doi.org/10.1145/3842654.3848534}
}

@inproceedings{wang-kvcache,
  author    = {Jiahao Wang and Jinbo Han and Xingda Wei and Sijie Shen and Dingyan Zhang and Chenguang Fang and
              Rong Chen and Wenyuan Yu and Haibo Chen},
  title     = {{KVCache} Cache in the Wild: Characterizing and Optimizing {KVCache} Cache at a Large Cloud Provider},
  booktitle = {2025 USENIX Annual Technical Conference (USENIX ATC 25)},
  pages     = {465--482},
  year      = {2025},
  url       = {https://www.usenix.org/conference/atc25/presentation/wang-jiahao}
}

@inproceedings{servegen,
  author = {Xiang, Yuxing and Li, Xue and Qian, Kun and Zhang, Yan and Yu, Wenyuan and Zhai, Ennan and
            Jin, Xin and Zhou, Jingren},
  title = {{ServeGen}: Workload Characterization and Generation of Large Language Model Serving in Production},
  booktitle = {23rd USENIX Symposium on Networked Systems Design and Implementation (NSDI '26)},
  pages = {1845--1859},
  year = {2026}
}

@inproceedings{burstgpt,
  author = {Wang, Yuxin and Chen, Yuhan and Li, Zeyu and Kang, Xueze and Fang, Yuchu and Zhou, Yeju and
            Zheng, Yang and Tang, Zhenheng and He, Xin and Guo, Rui and Wang, Xin and Wang, Qiang and
            Zhou, Amelie Chi and Chu, Xiaowen},
  title = {{BurstGPT}: A Real-World Workload Dataset to Optimize {LLM} Serving Systems},
  booktitle = {Proceedings of the 31st ACM SIGKDD Conference on Knowledge Discovery and Data Mining (KDD '25)},
  year = {2025}
}

@inproceedings{splitwise,
  author = {Patel, Pratyush and Choukse, Esha and Zhang, Chaojie and Shah, Aashaka and Goiri, {\'I}{\~n}igo and
            Maleki, Saeed and Bianchini, Ricardo},
  title = {Splitwise: Efficient Generative {LLM} Inference Using Phase Splitting},
  booktitle = {51st ACM/IEEE Annual International Symposium on Computer Architecture (ISCA '24)},
  year = {2024}
}

@inproceedings{dynamollm,
  author = {Stojkovic, Jovan and Zhang, Chaojie and Goiri, {\'I}{\~n}igo and Torrellas, Josep and Choukse, Esha},
  title = {{DynamoLLM}: Designing {LLM} Inference Clusters for Performance and Energy Efficiency},
  booktitle = {2025 IEEE International Symposium on High Performance Computer Architecture (HPCA)},
  pages = {1348--1362},
  year = {2025}
}

@inproceedings{mooncake,
  author = {Qin, Ruoyu and Li, Zheming and He, Weiran and Cui, Jialei and Ren, Feng and Zhang, Mingxing and
            Wu, Yongwei and Zheng, Weimin and Xu, Xinran},
  title = {Mooncake: Trading More Storage for Less Computation --- A {KVCache}-centric Architecture for Serving
           {LLM} Chatbot},
  booktitle = {23rd USENIX Conference on File and Storage Technologies (FAST '25)},
  pages = {155--170},
  year = {2025}
}

@inproceedings{opentela,
  author = {Yao, Xiaozhe and Jiang, Youhe and Badanin, Ilia and Hu, Qinghao and Smith, Robert Matthew and
            Yuan, Binhang and Schlag, Imanol and Yoneki, Eiko and Klimovic, Ana},
  title = {{OpenTela}: Unifying Decentralized Computing Resources for Heterogeneous {LLM} Serving},
  booktitle = {20th USENIX Symposium on Operating Systems Design and Implementation (OSDI '26)},
  pages = {1821--1838},
  year = {2026}
}

@misc{year-llm-serving,
  author = {Nixon, William and Durbin, Jon and Standhartinger, Florian and Gunawi, Haryadi S. and Yang, Juncheng},
  title = {A Year in {LLM} Serving: Workload Evolution, Caching and Load-Balancing},
  year = {2026},
  howpublished = {arXiv:2608.13573}
}

@inproceedings{where-time-goes,
  author = {Karatay Demiray, B{\"u}{\c{s}}ra and Yousefzadeh-Asl-Miandoab, Ehsan and Garbinato, Beno{\^i}t and
            T{\"o}z{\"u}n, P{\i}nar and Delgado, Pamela},
  title = {Where the Time Goes: Analysis of a Public {LLM} Serving System},
  booktitle = {Proceedings of the Sixth European Workshop on Machine Learning and Systems (EuroMLSys '26)},
  pages = {171--182},
  year = {2026},
  doi = {10.1145/3805621.3807650}
}

@inproceedings{orca,
  author    = {Gyeong-In Yu and Joo Seong Jeong and Geon-Woo Kim and Soojeong Kim and Byung-Gon Chun},
  title     = {Orca: A Distributed Serving System for {Transformer-Based} Generative Models},
  booktitle = {16th USENIX Symposium on Operating Systems Design and Implementation (OSDI 22)},
  pages     = {521--538},
  year      = {2022},
  url       = {https://www.usenix.org/conference/osdi22/presentation/yu}
}

@inproceedings{sarathi,
  author    = {Amey Agrawal and Nitin Kedia and Ashish Panwar and Jayashree Mohan and Nipun Kwatra and
              Bhargav Gulavani and Alexey Tumanov and Ramachandran Ramjee},
  title     = {Taming {Throughput-Latency} Tradeoff in {LLM} Inference with {Sarathi-Serve}},
  booktitle = {18th USENIX Symposium on Operating Systems Design and Implementation (OSDI 24)},
  pages     = {117--134},
  year      = {2024},
  url       = {https://www.usenix.org/conference/osdi24/presentation/agrawal}
}

@inproceedings{distserve,
  author    = {Yinmin Zhong and Shengyu Liu and Junda Chen and Jianbo Hu and Yibo Zhu and Xuanzhe Liu and
              Xin Jin and Hao Zhang},
  title     = {{DistServe}: Disaggregating Prefill and Decoding for Goodput-optimized Large Language Model Serving},
  booktitle = {18th USENIX Symposium on Operating Systems Design and Implementation (OSDI 24)},
  pages     = {193--210},
  year      = {2024},
  url       = {https://www.usenix.org/conference/osdi24/presentation/zhong-yinmin}
}

@inproceedings{cachedattention,
  author    = {Bin Gao and Zhuomin He and Puru Sharma and Qingxuan Kang and Djordje Jevdjic and Junbo Deng and
              Xingkun Yang and Zhou Yu and Pengfei Zuo},
  title     = {{Cost-Efficient} Large Language Model Serving for Multi-turn Conversations with {CachedAttention}},
  booktitle = {2024 USENIX Annual Technical Conference (USENIX ATC 24)},
  pages     = {111--126},
  year      = {2024},
  url       = {https://www.usenix.org/conference/atc24/presentation/gao-bin-cost}
}

@inproceedings{cacheblend,
  author    = {Yao, Jiayi and Li, Hanchen and Liu, Yuhan and Ray, Siddhant and Cheng, Yihua and
              Zhang, Qizheng and Du, Kuntai and Lu, Shan and Jiang, Junchen},
  title     = {{CacheBlend}: Fast Large Language Model Serving for {RAG} with Cached Knowledge Fusion},
  booktitle = {Proceedings of the Twentieth European Conference on Computer Systems},
  pages     = {94--109},
  year      = {2025},
  doi       = {10.1145/3689031.3696098},
  url       = {https://doi.org/10.1145/3689031.3696098}
}

@misc{lmcache,
  author       = {Yuhan Liu and Yihua Cheng and Jiayi Yao and Yuwei An and Xiaokun Chen and Shaoting Feng and
              Yuyang Huang and Samuel Shen and Rui Zhang and Kuntai Du and Junchen Jiang},
  title        = {{LMCache}: An Efficient {KV} Cache Layer for Enterprise-Scale {LLM} Inference},
  year         = {2025},
  howpublished = {arXiv:2510.09665},
  url          = {https://arxiv.org/abs/2510.09665}
}

@inproceedings{parrot,
  author    = {Chaofan Lin and Zhenhua Han and Chengruidong Zhang and Yuqing Yang and Fan Yang and
              Chen Chen and Lili Qiu},
  title     = {Parrot: Efficient Serving of {LLM-based} Applications with Semantic Variable},
  booktitle = {18th USENIX Symposium on Operating Systems Design and Implementation (OSDI 24)},
  pages     = {929--945},
  year      = {2024},
  url       = {https://www.usenix.org/conference/osdi24/presentation/lin-chaofan}
}

@inproceedings{infercept,
  author    = {Abhyankar, Reyna and He, Zijian and Srivatsa, Vikranth and Zhang, Hao and Zhang, Yiying},
  title     = {{I}nfer{C}ept: Efficient Intercept Support for Augmented Large Language Model Inference},
  booktitle = {Proceedings of the 41st International Conference on Machine Learning},
  series    = {Proceedings of Machine Learning Research},
  volume    = {235},
  pages     = {81--95},
  year      = {2024},
  url       = {https://proceedings.mlr.press/v235/abhyankar24a.html}
}

@inproceedings{agentix,
  author    = {Michael Luo and Xiaoxiang Shi and Colin Cai and Tianjun Zhang and Justin Wong and
              Yichuan Wang and Chi Wang and Yanping Huang and Zhifeng Chen and Joseph E. Gonzalez and
              Ion Stoica},
  title     = {Agentix: An Efficient Serving Engine for {LLM} Agents as General Programs},
  booktitle = {23rd USENIX Symposium on Networked Systems Design and Implementation (NSDI 26)},
  pages     = {2443--2459},
  year      = {2026},
  url       = {https://www.usenix.org/conference/nsdi26/presentation/luo}
}

@misc{continuum,
  author       = {Hanchen Li and Runyuan He and Qiuyang Mang and Qizheng Zhang and Huanzhi Mao and
              Xiaokun Chen and Hangrui Zhou and Huanchen Zhang and Alvin Cheung and Joseph Gonzalez and
              Ion Stoica},
  title        = {Continuum: Efficient and Robust Multi-Turn {LLM} Agent Scheduling with {KV} Cache Time-to-Live},
  year         = {2026},
  howpublished = {arXiv:2511.02230},
  url          = {https://arxiv.org/abs/2511.02230}
}

@inproceedings{kvflow,
  author    = {Pan, Zaifeng and Patel, Ajjkumar Dahyalal and Shen, Yipeng and Hu, Zhengding and Guan, Yue and
              Li, Wan-Lu and Qin, Lianhui and Wang, Yida and Ding, Yufei},
  title     = {{KVFlow}: Efficient Prefix Caching for Accelerating {LLM}-Based Multi-Agent Workflows},
  booktitle = {Advances in Neural Information Processing Systems 38},
  pages     = {139912--139931},
  year      = {2025},
  doi       = {10.52202/085713-4208},
  url       = {https://doi.org/10.52202/085713-4208}
}

@inproceedings{llumnix,
  author    = {Biao Sun and Ziming Huang and Hanyu Zhao and Wencong Xiao and Xinyi Zhang and Yong Li and
              Wei Lin},
  title     = {Llumnix: Dynamic Scheduling for Large Language Model Serving},
  booktitle = {18th USENIX Symposium on Operating Systems Design and Implementation (OSDI 24)},
  pages     = {173--191},
  year      = {2024},
  url       = {https://www.usenix.org/conference/osdi24/presentation/sun-biao}
}

@article{frugalgpt,
  author  = {Lingjiao Chen and Matei Zaharia and James Zou},
  title   = {Frugal{GPT}: How to Use Large Language Models While Reducing Cost and Improving Performance},
  journal = {Transactions on Machine Learning Research},
  year    = {2024},
  url     = {https://openreview.net/forum?id=cSimKw5p6R}
}

@inproceedings{routellm,
  author    = {Ong, Isaac and Almahairi, Amjad and Wu, Vincent and Chiang, Wei-Lin and Wu, Tianhao and
              Gonzalez, Joseph E and Kadous, M and Stoica, Ion},
  title     = {{RouteLLM}: Learning to Route {LLMs} from Preference Data},
  booktitle = {International Conference on Learning Representations},
  pages     = {34433--34448},
  year      = {2025},
  url       = {https://proceedings.iclr.cc/paper_files/paper/2025/hash/5503a7c69d48a2f86fc00b3dc09de686-Abstract-Conference.html}
}

@inproceedings{petals,
  author    = {Borzunov, Alexander and Baranchuk, Dmitry and Dettmers, Tim and Riabinin, Maksim and
              Belkada, Younes and Chumachenko, Artem and Samygin, Pavel and Raffel, Colin},
  title     = {Petals: Collaborative Inference and Fine-tuning of Large Models},
  booktitle = {Proceedings of the 61st Annual Meeting of the {A}ssociation for {C}omputational {L}inguistics (Volume 3: System Demonstrations)},
  pages     = {558--568},
  year      = {2023},
  doi       = {10.18653/v1/2023.acl-demo.54},
  url       = {https://aclanthology.org/2023.acl-demo.54/}
}

@inproceedings{hexgen,
  author    = {Jiang, Youhe and Yan, Ran and Yao, Xiaozhe and Zhou, Yang and Chen, Beidi and Yuan, Binhang},
  title     = {{H}ex{G}en: Generative Inference of Large Language Model over Heterogeneous Environment},
  booktitle = {Proceedings of the 41st International Conference on Machine Learning},
  series    = {Proceedings of Machine Learning Research},
  volume    = {235},
  pages     = {21946--21961},
  year      = {2024},
  url       = {https://proceedings.mlr.press/v235/jiang24f.html}
}

@inproceedings{helix,
  author    = {Mei, Yixuan and Zhuang, Yonghao and Miao, Xupeng and Yang, Juncheng and Jia, Zhihao and
              Vinayak, Rashmi},
  title     = {Helix: Serving Large Language Models over Heterogeneous {GPUs} and Network via Max-Flow},
  booktitle = {Proceedings of the 30th ACM International Conference on Architectural Support for Programming Languages and Operating Systems, Volume 1},
  pages     = {586--602},
  year      = {2025},
  doi       = {10.1145/3669940.3707215},
  url       = {https://doi.org/10.1145/3669940.3707215}
}

@inproceedings{thunderserve,
  author    = {Jiang, Youhe and Fu, Fangcheng and Yao, Xiaozhe and Wang, Taiyi and Cui, Bin and
              Klimovic, Ana and Yoneki, Eiko},
  title     = {{ThunderServe}: High-performance and Cost-efficient {LLM} Serving in Cloud Environments},
  booktitle = {Proceedings of Machine Learning and Systems},
  year      = {2025},
  url       = {https://proceedings.mlsys.org/paper_files/paper/2025/hash/c2a0e26dd9ee7d57e92bb1c24b39659a-Abstract-Conference.html}
}

@inproceedings{skypilot,
  author    = {Zongheng Yang and Zhanghao Wu and Michael Luo and Wei-Lin Chiang and Romil Bhardwaj and
              Woosuk Kwon and Siyuan Zhuang and Frank Sifei Luan and Gautam Mittal and Scott Shenker and
              Ion Stoica},
  title     = {{SkyPilot}: An Intercloud Broker for Sky Computing},
  booktitle = {20th USENIX Symposium on Networked Systems Design and Implementation (NSDI 23)},
  pages     = {437--455},
  year      = {2023},
  url       = {https://www.usenix.org/conference/nsdi23/presentation/yang-zongheng}
}

@inproceedings{skyserve,
  author    = {Mao, Ziming and Xia, Tian and Wu, Zhanghao and Chiang, Wei-Lin and Griggs, Tyler and
              Bhardwaj, Romil and Yang, Zongheng and Shenker, Scott and Stoica, Ion},
  title     = {{SkyServe}: Serving {AI} Models across Regions and Clouds with Spot Instances},
  booktitle = {Proceedings of the Twentieth European Conference on Computer Systems},
  pages     = {159--175},
  year      = {2025},
  doi       = {10.1145/3689031.3717459},
  url       = {https://doi.org/10.1145/3689031.3717459}
}

@inproceedings{sing,
  author    = {Xu, Kaiqiang and Sun, Decang and Wang, Hao and Ren, Zhenghang and Wan, Xinchen and
              Liao, Xudong and Wang, Zilong and Zhang, Junxue and Chen, Kai},
  title     = {Design and Operation of Shared Machine Learning Clusters on Campus},
  booktitle = {Proceedings of the 30th ACM International Conference on Architectural Support for Programming Languages and Operating Systems, Volume 1},
  pages     = {295--310},
  year      = {2025},
  doi       = {10.1145/3669940.3707266},
  url       = {https://doi.org/10.1145/3669940.3707266}
}

@misc{agentic_coding_wild,
  author       = {Banruo Liu and Haoran Qiu and {\'I}{\~n}igo Goiri and Rodrigo Fonseca and Ricardo Bianchini and
              Esha Choukse},
  title        = {Agentic Coding in the Wild: Characterizing {GitHub} {Copilot} Traces at Production Scale},
  year         = {2026},
  howpublished = {arXiv:2608.00101},
  url          = {https://arxiv.org/abs/2608.00101}
}

@misc{tracelab,
  author       = {Kan Zhu and Mathew Jacob and Chenxi Ma and Yi Pan and Stephanie Wang and
              Arvind Krishnamurthy and Baris Kasikci},
  title        = {{TraceLab}: Characterizing Coding Agent Workloads for {LLM} Serving},
  year         = {2026},
  howpublished = {arXiv:2606.30560},
  url          = {https://arxiv.org/abs/2606.30560}
}

@misc{cachewise,
  author       = {Shubham Tiwari and Tapan Chugh and Nash Rickert and Simon Peter and Ratul Mahajan and
              Haiying Shen},
  title        = {{CacheWise}: Understanding Workloads and Optimizing {KVCache} Management for Efficiently Serving {LLM} Coding Agents},
  year         = {2026},
  howpublished = {arXiv:2606.16824},
  url          = {https://arxiv.org/abs/2606.16824}
}

@inproceedings{planetlab,
  author    = {Larry Peterson and Andy Bavier and Marc E. Fiuczynski and Steve Muir},
  title     = {Experiences Building {PlanetLab}},
  booktitle = {7th USENIX Symposium on Operating Systems Design and Implementation (OSDI 06)},
  year      = {2006},
  url       = {https://www.usenix.org/conference/osdi-06/experiences-building-planetlab}
}

@inproceedings{cloudlab,
  author    = {Dmitry Duplyakin and Robert Ricci and Aleksander Maricq and Gary Wong and Jonathon Duerig and
              Eric Eide and Leigh Stoller and Mike Hibler and David Johnson and Kirk Webb and
              Aditya Akella and Kuangching Wang and Glenn Ricart and Larry Landweber and Chip Elliott and
              Michael Zink and Emmanuel Cecchet and Snigdhaswin Kar and Prabodh Mishra},
  title     = {The Design and Operation of {CloudLab}},
  booktitle = {2019 USENIX Annual Technical Conference (USENIX ATC 19)},
  pages     = {1--14},
  year      = {2019},
  url       = {https://www.usenix.org/conference/atc19/presentation/duplyakin}
}

@inproceedings{chameleon,
  author    = {Kate Keahey and Jason Anderson and Zhuo Zhen and Pierre Riteau and Paul Ruth and
              Dan Stanzione and Mert Cevik and Jacob Colleran and Haryadi S. Gunawi and Cody Hammock and
              Joe Mambretti and Alexander Barnes and Fran{\c c}ois Halbah and Alex Rocha and Joe Stubbs},
  title     = {Lessons Learned from the {Chameleon} Testbed},
  booktitle = {2020 USENIX Annual Technical Conference (USENIX ATC 20)},
  pages     = {219--233},
  year      = {2020},
  url       = {https://www.usenix.org/conference/atc20/presentation/keahey}
}

@misc{litellm,
  author       = {{BerriAI}},
  title        = {{LiteLLM}},
  howpublished = {\url{https://github.com/BerriAI/litellm}},
  year         = {2026},
  note         = {Accessed December 2, 2026}
}

@misc{portkey,
  author       = {{Portkey}},
  title        = {{Portkey AI Gateway}},
  howpublished = {\url{https://github.com/Portkey-AI/gateway}},
  year         = {2026},
  note         = {Accessed December 2, 2026}
}

@misc{openrouter,
  author       = {{OpenRouter}},
  title        = {{OpenRouter}},
  howpublished = {\url{https://openrouter.ai/}},
  year         = {2026},
  note         = {Accessed December 2, 2026}
}

@misc{llama3,
  author       = {Aaron Grattafiori and others},
  title        = {The {Llama} 3 Herd of Models},
  year         = {2024},
  howpublished = {arXiv:2407.21783},
  url          = {https://arxiv.org/abs/2407.21783}
}

@misc{deepseekv3,
  author       = {{DeepSeek-AI} and others},
  title        = {{DeepSeek-V3} Technical Report},
  year         = {2025},
  howpublished = {arXiv:2412.19437},
  url          = {https://arxiv.org/abs/2412.19437}
}

@misc{qwen3,
  author       = {An Yang and others},
  title        = {Qwen3 Technical Report},
  year         = {2025},
  howpublished = {arXiv:2505.09388},
  url          = {https://arxiv.org/abs/2505.09388}
}

@inproceedings{react,
  author    = {Shunyu Yao and Jeffrey Zhao and Dian Yu and Nan Du and Izhak Shafran and
              Karthik R Narasimhan and Yuan Cao},
  title     = {{ReAct}: Synergizing Reasoning and Acting in Language Models},
  booktitle = {The Eleventh International Conference on Learning Representations},
  year      = {2023},
  url       = {https://openreview.net/forum?id=WE_vluYUL-X}
}

@inproceedings{sweagent,
  author    = {Yang, John and Jimenez, Carlos and Wettig, Alexander and Lieret, Kilian and Yao, Shunyu and
              Narasimhan, Karthik and Press, Ofir},
  title     = {{SWE-agent}: {Agent-Computer} Interfaces Enable Automated Software Engineering},
  booktitle = {Advances in Neural Information Processing Systems 37},
  pages     = {50528--50652},
  year      = {2024},
  doi       = {10.52202/079017-1601},
  url       = {https://doi.org/10.52202/079017-1601}
}

@inproceedings{conserve,
  author    = {Qiao, Yifan and Yu, Shan and Anzai, Shu and Ma, Haoran and Yang, Shuo and Wang, Yang and
              Kim, Miryung and Wu, Yongji and Zhou, Yang and Xing, Jiarong and Gonzalez, Joseph E. and
              Stoica, Ion and Xu, Harry},
  title     = {{C}on{S}erve: {Fine-Grained} {GPU} Harvesting for {LLM} Online and Offline Co-Serving},
  booktitle = {Proceedings of the 43rd International Conference on Machine Learning},
  series    = {Proceedings of Machine Learning Research},
  volume    = {306},
  pages     = {101429--101443},
  year      = {2026},
  url       = {https://proceedings.mlr.press/v306/qiao26i.html}
}

@misc{openai_api,
  author       = {{OpenAI}},
  title        = {{OpenAI API Reference}: {API} Overview},
  howpublished = {\url{https://developers.openai.com/api/reference/overview}},
  year         = {2026},
  note         = {Accessed December 2, 2026}
}

@misc{anthropic_api,
  author       = {{Anthropic}},
  title        = {{Claude Platform Docs}: {API} Overview},
  howpublished = {\url{https://platform.claude.com/docs/en/api/overview}},
  year         = {2026},
  note         = {Accessed December 2, 2026}
}

@inproceedings{bronson2021metastable,
  author    = {Bronson, Nathan and Aghayev, Abutalib and Charapko, Aleksey and Zhu, Timothy},
  title     = {Metastable Failures in Distributed Systems},
  booktitle = {Proceedings of the Workshop on Hot Topics in Operating Systems (HotOS '21)},
  publisher = {ACM},
  year      = {2021},
  doi       = {10.1145/3458336.3465286},
  url       = {https://doi.org/10.1145/3458336.3465286}
}

@inproceedings{huang2022metastable,
  author    = {Lexiang Huang and Matthew Magnusson and Abishek Bangalore Muralikrishna and Salman Estyak and Rebecca Isaacs and Abutalib Aghayev and Timothy Zhu and Aleksey Charapko},
  title     = {Metastable Failures in the Wild},
  booktitle = {16th USENIX Symposium on Operating Systems Design and Implementation (OSDI 22)},
  publisher = {USENIX Association},
  year      = {2022},
  url       = {https://www.usenix.org/conference/osdi22/presentation/huang-lexiang}
}

@inproceedings{xie2026strata,
  author    = {Zhiqiang Xie and Ziyi Xu and Mark Zhao and Yuwei An and Vikram Sharma Mailthody and Scott Mahlke and Michael Garland and Christos Kozyrakis},
  title     = {Strata: Hierarchical Context Caching for Long Context Language Model Serving},
  booktitle = {20th USENIX Symposium on Operating Systems Design and Implementation (OSDI 26)},
  publisher = {USENIX Association},
  year      = {2026},
  url       = {https://www.usenix.org/conference/osdi26/presentation/xie-zhiqiang}
}

@techreport{chatgpt_usage,
  author      = {Chatterji, Aaron and Cunningham, Thomas and Deming, David and Hitzig, Zoe and Ong, Christopher and
                Shan, Carl Yan and Wadman, Kevin},
  title       = {How People Use {ChatGPT}},
  institution = {National Bureau of Economic Research},
  type        = {Working Paper},
  number      = {34255},
  year        = {2025},
  month       = sep,
  doi         = {10.3386/w34255},
  url         = {https://www.nber.org/papers/w34255}
}

@misc{economic_index,
  author       = {Kunal Handa and Alex Tamkin and Miles McCain and Saffron Huang and Esin Durmus and Sarah Heck and
                 Jared Mueller and Jerry Hong and Stuart Ritchie and Tim Belonax and Kevin K. Troy and Dario Amodei and
                 Jared Kaplan and Jack Clark and Deep Ganguli},
  title        = {Which Economic Tasks are Performed with {AI}? {Evidence} from Millions of {Claude} Conversations},
  year         = {2025},
  howpublished = {arXiv:2503.04761},
  url          = {https://arxiv.org/abs/2503.04761}
}

@inproceedings{seagull,
  author    = {Tian Guo and Upendra Sharma and Timothy Wood and Sambit Sahu and Prashant Shenoy},
  title     = {Seagull: Intelligent Cloud Bursting for Enterprise Applications},
  booktitle = {2012 USENIX Annual Technical Conference (USENIX ATC 12)},
  pages     = {361--366},
  year      = {2012},
  url       = {https://www.usenix.org/conference/atc12/technical-sessions/presentation/guo}
}

@inproceedings{lampson_hints,
  author    = {Lampson, Butler W.},
  title     = {Hints for Computer System Design},
  booktitle = {Proceedings of the Ninth ACM Symposium on Operating Systems Principles (SOSP '83)},
  pages     = {33--48},
  year      = {1983},
  doi       = {10.1145/800217.806614},
  url       = {https://doi.org/10.1145/800217.806614}
}

@inproceedings{openhands,
  author    = {Wang, Xingyao and Li, Boxuan and Song, Yufan and Xu, Frank F and Tang, Xiangru and Zhuge, Mingchen and
              Pan, Jiayi and Song, Yueqi and Li, Bowen and Singh, Jaskirat and Tran, Hoang and Li, Fuqiang and
              Ma, Ren and Zheng, Mingzhang and Qian, Bill and Shao, Daniel and Muennighoff, Niklas and
              Zhang, Yizhe and Hui, Binyuan and Lin, Junyang and Brennan, Robert and Peng, Hao and Ji, Heng and
              Neubig, Graham},
  title     = {{OpenHands}: An Open Platform for {AI} Software Developers as Generalist Agents},
  booktitle = {International Conference on Learning Representations},
  pages     = {65882--65919},
  year      = {2025},
  url       = {https://proceedings.iclr.cc/paper_files/paper/2025/hash/a4b6ad6b48850c0c331d1259fc66a69c-Abstract-Conference.html}
}

@inproceedings{cloud_incidents_llm,
  author    = {Ahmed, Toufique and Ghosh, Supriyo and Bansal, Chetan and Zimmermann, Thomas and Zhang, Xuchao and
              Rajmohan, Saravan},
  title     = {Recommending Root-Cause and Mitigation Steps for Cloud Incidents using Large Language Models},
  booktitle = {2023 IEEE/ACM 45th International Conference on Software Engineering (ICSE)},
  pages     = {1737--1749},
  year      = {2023},
  doi       = {10.1109/ICSE48619.2023.00149},
  url       = {https://doi.org/10.1109/ICSE48619.2023.00149}
}

@inproceedings{rcacopilot,
  author    = {Chen, Yinfang and Xie, Huaibing and Ma, Minghua and Kang, Yu and Gao, Xin and Shi, Liu and
              Cao, Yunjie and Gao, Xuedong and Fan, Hao and Wen, Ming and Zeng, Jun and Ghosh, Supriyo and
              Zhang, Xuchao and Zhang, Chaoyun and Lin, Qingwei and Rajmohan, Saravan and Zhang, Dongmei and
              Xu, Tianyin},
  title     = {Automatic Root Cause Analysis via Large Language Models for Cloud Incidents},
  booktitle = {Proceedings of the Nineteenth European Conference on Computer Systems},
  pages     = {674--688},
  year      = {2024},
  doi       = {10.1145/3627703.3629553},
  url       = {https://doi.org/10.1145/3627703.3629553}
}

@inproceedings{serverlessllm,
  author    = {Yao Fu and Leyang Xue and Yeqi Huang and Andrei-Octavian Brabete and Dmitrii Ustiugov and
              Yuvraj Patel and Luo Mai},
  title     = {{ServerlessLLM}: {Low-Latency} Serverless Inference for Large Language Models},
  booktitle = {18th USENIX Symposium on Operating Systems Design and Implementation (OSDI 24)},
  pages     = {135--153},
  year      = {2024},
  url       = {https://www.usenix.org/conference/osdi24/presentation/fu}
}

@misc{bezos2016letter,
  author = {Bezos, Jeff},
  title = {2015 Letter to Shareholders},
  howpublished = {Amazon.com, Inc.},
  year = {2016}
}

@misc{liu2026nimbus,
  title         = {Hybrid Inference: Serving {LLMs} on Local {GPUs} with {SLO}-Aware Remote Offloading},
  author        = {Glen Liu and Muxin Tian and Yiyu Liu and Zhaoyuan Su and Juncheng Yang},
  year          = {2026},
  eprint        = {2612.26123},
  archivePrefix = {arXiv},
  primaryClass  = {cs.DC},
  url           = {https://arxiv.org/abs/2612.26123}
}

\end{document}